\documentclass[aps,prx,twocolumn,10pt]{revtex4-2}

\usepackage{amsmath,amssymb,graphicx,bm,booktabs}
\usepackage{fix-cm}
\usepackage{xcolor,microtype}
\usepackage{etoolbox}
\usepackage{hyperref}
\usepackage{orcidlink}
\hypersetup{hidelinks,
  pdftitle={Nonclassicality and noise-induced coherences in coordinate-resolved vibronic motion},
  pdfauthor={Farhan T. Chowdhury and Amro Dodin}}
\ifdefined\pdfminorversion\pdfminorversion=7\fi

\newcommand{\ket}[1]{\lvert #1\rangle}
\newcommand{\bra}[1]{\langle #1\rvert}
\newcommand{\braket}[2]{\langle #1\vert #2\rangle}
\newcommand{\mel}[3]{\langle #1\vert #2\vert #3\rangle}
\newcommand{\Szero}{\ket{S_0}}
\newcommand{\Sone}{\ket{S_1}}
\newcommand{\sx}{\hat{\sigma}_x}
\newcommand{\rhat}{\hat{\rho}}
\newcommand{\Tr}{\operatorname{Tr}}
\newcommand{\eV}{\mathrm{eV}}
\newcommand{\fs}{\mathrm{fs}}

\newcommand{\dd}{\mathrm{d}}
\newcommand{\Eavg}{\mathbb{E}}

\usepackage{listings}
\usepackage[breakable]{tcolorbox}
\definecolor{softwarecolour}{RGB}{50,136,140}
\lstdefinestyle{juliabox}{
  basicstyle=\small\ttfamily,
  columns=fullflexible,
  keepspaces=true,
  showstringspaces=false,
  breaklines=true,
  breakatwhitespace=true,
  numbers=none,
  xleftmargin=0.6em,
  xrightmargin=0.4em,
  aboveskip=0.25em,
  belowskip=0.25em
}
\newtcolorbox{softwarebox}[2][]{
  colback=softwarecolour!5!white,
  colframe=softwarecolour!75!black,
  fontupper=\small,
  fonttitle=\bfseries\small,
  title=#2,
  #1
}

\begin{document}

\title{Nonclassicality and noise-induced coherences in coordinate-resolved vibronic motion}
\author{Farhan T.\ Chowdhury\,\orcidlink{0000-0001-8229-2374}}
\author{Amro Dodin\,\orcidlink{0000-0002-7258-7117}}
\email{dodin.4@osu.edu}
\affiliation{Department of Chemistry and Biochemistry, The Ohio State University, Columbus, Ohio 43210, United States}

\begin{abstract}
Noise-induced coherences (NICs) represent departures from classical kinetics between energy eigenstates, but it remains unclear when they represent nonclassical molecular motion.
We address this question through a combined vibronic and phase-space analysis of the two-state, two-mode (2S2M) model of retinal photoisomerization, considering both impulsive Franck--Condon excitation and continuous excitation by incoherent light.
A partial Wigner analysis shows that neither of these exciting fields, nor the phonon bath, directly generates electronic coherence, which instead develops through the diabatic coupling.
We test this picture by comparing secular and nonsecular Bloch--Redfield (BR) master equations with the mapping approach to surface hopping (MASH), which propagates the nuclei along classical trajectories.
Discarding NICs through the secular approximation imposes classical kinetics but unphysically delocalizes the density in coordinate space.
Retaining them instead yields early-time densities and quantum yields that closely match MASH, as corroborated by a distance metric between vibronic density operators.
The BR nuclear Wigner functions develop regions of negative weight with or without the secular approximation, which MASH does not reproduce, demonstrating that excitation by noise can create and potentially exploit nonclassical states.
NICs therefore bring the BR dynamics closer to the semiclassical MASH description, while the nonclassicality of the nuclear state is a separate property.
Coherence in the energy eigenbasis should thus not necessarily be equated with quantum behavior, nor its removal with the classical limit of nuclear degrees of freedom.
\end{abstract}

\maketitle

\section{Introduction}
\label{sec:introduction}

Coherences and their coupling to eigenstate populations~\cite{dirac27rad} are a hallmark of quantum mechanics, encoding the interference effects that underpin quantum technologies. 
In traditional approaches, an external field is engineered to prepare a specific set of coherences which must then be protected from external noise until the desired quantum operation is completed.
In practice, it is often challenging to achieve sufficient isolation from the noisy environment \cite{brumer18review, prl19ic, wu25partial, jcp26inc, roggors26single}.
However, theoretical studies of open quantum systems suggest a surprising alternative. 
Noise itself can generate coherences, which have been predicted to influence energy transport \cite{dorfman13reactioncenter}, the efficiency of quantum heat engines \cite{dorfman18efficiency}, photochemical yields \cite{tscherbul15retinal}, and the statistics of work and heat exchange \cite{sarmah24fluctuations}.
This observation opens the door to a new paradigm of noise-enabled quantum devices, in which a quantum system or its surroundings are engineered to produce and exploit a coherent response to environmental noise, significantly reducing the need for system isolation.
Designing such devices requires a physical picture of how noise-induced coherences (NICs) arise, which features of a system control them, and when they represent genuinely nonclassical features.
Previous studies have relied on density matrix methods formulated in the energy eigenbasis, where NICs appear as off-diagonal elements between eigenstates, obscuring the underlying motion that generates the coherences.
In this basis, NICs are identified as departures from classical rate kinetics between eigenstates, which is only one of several senses in which the dynamics of a molecule can be considered ``classical''.

Here, we develop a phase-space description of NICs and use it to investigate their origin in a two-state two-mode (2S2M) model, a minimal test system in which nonadiabatic dynamics can be studied in both phase space and the vibronic eigenbasis.
Although originally developed to describe retinal photoisomerization \cite{hahn00retinal}, we use this model as a well-characterized setting for studying NICs \cite{tscherbul15retinal,dodin19ness,chuang22wavepacket,axelrod19retinal}, rather than as a quantitative description of retinal.
We consider two limiting forms of excitation: idealized Franck--Condon (FC) excitation, which is sudden and coherent, and continuous excitation by incoherent light, which is slow and noisy.
Although the resulting dynamics differ, we find that neither excitation itself creates coherence between electronic states.
In both cases, electronic coherence instead develops through the nonadiabatic coupling between electronic states and is transported by nuclear motion.
The phonon bath likewise does not directly generate electronic coherences, and instead acts locally on the nuclear motion.
We test this picture using two methods that rest on independent sets of approximations.
Nonsecular and secular Bloch--Redfield master equations treat the molecule fully quantum mechanically but its environment perturbatively, whereas the mapping approach to surface hopping (MASH) \cite{mash23} treats the environment explicitly but propagates the nuclei along classical trajectories coupled to quantum electronic states.
At early times, the nonsecular master equations and MASH closely agree on the coordinate-space densities and quantum yields, whereas the secular approximation, which discards NICs and reduces relaxation to classical rate kinetics, delocalizes the densities unphysically.
Retaining NICs therefore brings the master equation closer to the semiclassical description.
NICs thus mark the departure from classical rate kinetics that localized nuclear motion requires.
In phase space, however, the master equations yield negative regions of the nuclear Wigner function with or without the secular approximation and for both exciting fields, which MASH does not reproduce.
This modifies previous interpretations of NICs.
Noise can indeed produce potentially exploitable nonclassical behavior in quantum systems, but the NICs themselves are not necessary for Wigner negativity.
Coherence in the eigenbasis and nonclassicality are therefore distinct concepts which we disentangle here using a combined vibronic and phase-space analysis.
The relationship between these two concepts then depends on the nature of the vibronic eigenbasis and how it encodes nonclassicality.

The comparisons we make here involve three different senses of ``classicality''.
In the master equation framework, the notion of classicality is closely tied to the secular approximation.
The secular approximation neglects the rapidly oscillating population--coherence couplings and thereby prevents the generation of coherences between nondegenerate levels from populations, leaving the populations to follow a classical rate equation between energy eigenstates.
Partial secular approaches~\cite{tscherbul15psbr,farina19partial,praBR21,dodin21review} retain the slowly oscillating couplings between nearly degenerate levels, where noise-induced coherences matter most.
The nonsecular effects they describe therefore reflect deviations from \textit{classical kinetics}.
Semiclassical methods are classical in a second sense. MASH~\cite{mash23}, for example, propagates electronic mapping variables along \textit{classical nuclear phase-space trajectories} and reproduces the quantum--classical Liouville equation (QCLE)~\cite{kapral99mqc,mackernan02spinboson} through first order in time.
A third sense concerns the nuclear state rather than its equation of motion: a state whose Wigner function takes negative values cannot be read as a \textit{classical probability density} in phase space, and is nonclassical in this sense \cite{tannorIntroductionQuantumMechanics2007}.
These three senses need not coincide, and for molecules with dense manifolds of vibronic states there is no reason to expect that they do.

Distinguishing these senses of classicality has practical consequences both for how nonadiabatic dynamics are simulated and for how noise-enabled devices are designed.
First, the secular approximation is not, in general, a classical limit of nuclear motion.
It imposes classical kinetics between eigenstates by distorting how the environment acts on the nuclei, and should be avoided when the coordinate-resolved dynamics of molecules with dense manifolds of delocalized vibronic eigenstates are of interest.
The distortion is easily missed, because the total excited population can remain nearly unchanged while the density is placed in a different region of coordinate space.
Second, the presence of NICs does not establish that a system behaves quantum mechanically, nor does their absence establish that it behaves classically.
More coherence, then, does not necessarily signify more quantum behavior.
Establishing nonclassicality also requires a careful consideration of the eigenbasis itself.
A device intended to exploit nonclassical behavior must therefore be assessed for nonclassicality directly, e.g., in phase space, rather than through its coherences in the eigenbasis.
Third, MASH captures the effects of NICs on coordinate-space densities and quantum yields at early times without computing the vibronic eigenbasis, whose cost precludes realistic simulations that resolve the explicit atomic and molecular degrees of freedom that must be engineered in a real device, and thus presents a potential path to extend these studies to larger molecular systems~\cite{cyclochallenge26}.
The remainder of the paper is organized as follows:
Section~\ref{sec:model_landscape} introduces the 2S2M model, Sec.~\ref{sec:methods} presents the master equations, the semiclassical equations of motion, and the phase-space origin of coherences,
Secs.~\ref{sec:fc_history} and~\ref{sec:radiative_history} compare the dynamics after Franck--Condon excitation and under incoherent radiation, Sec.~\ref{sec:full_state_comparison} compares the full vibronic operators, and Sec.~\ref{sec:conclusion} discusses the implications.

\begin{figure*}[!t]
\includegraphics[width=\textwidth]{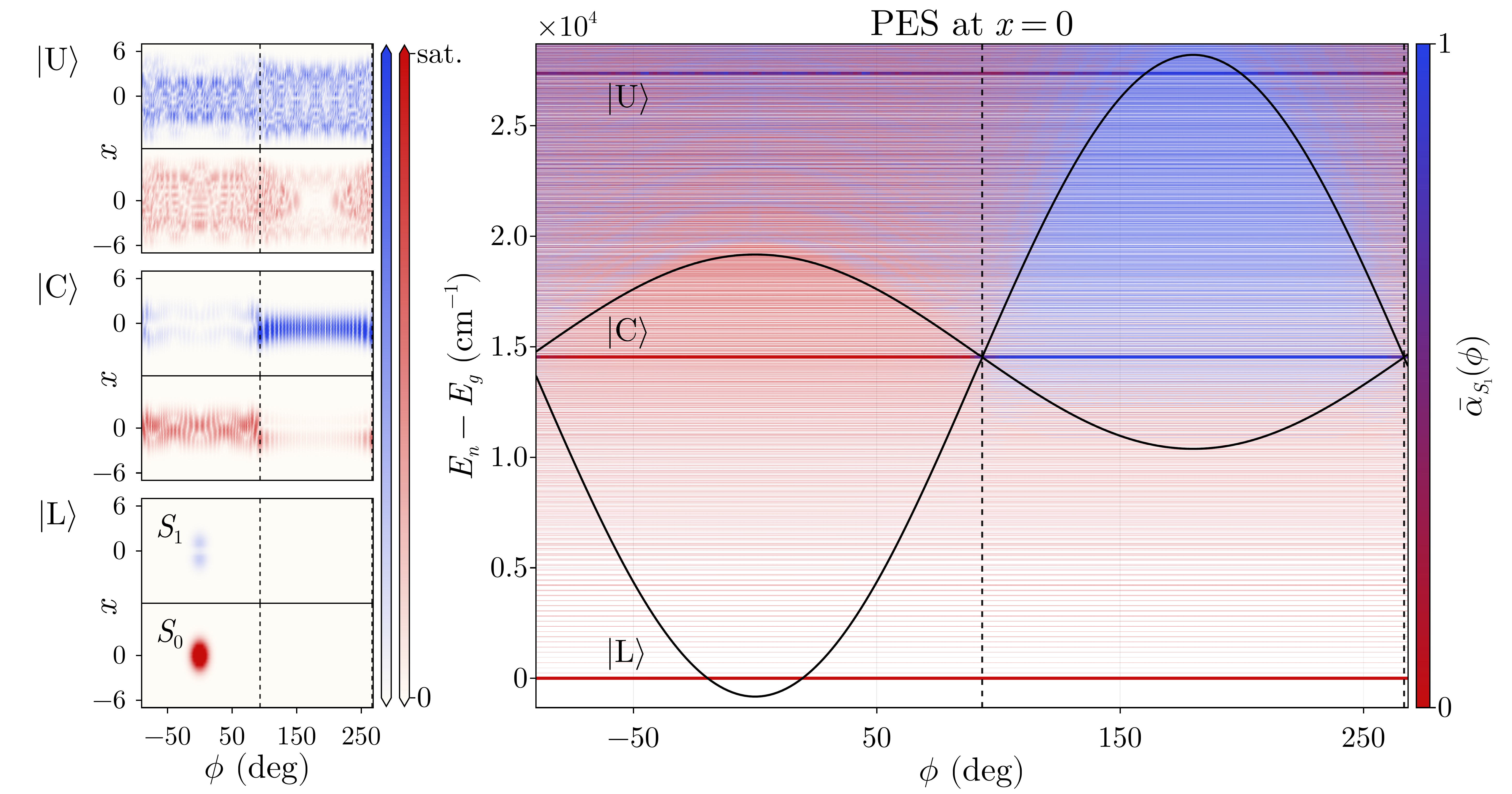}
\caption{Vibronic eigenstructure of the two-state, two-mode model. On the right, black curves show the adiabatic potential energy surfaces (PES) $V_-$ and $V_+$  on the $x=0$ slice, as the torsional angle $\phi$ varies. Since $V_{01}=\lambda x$ vanishes on this slice, the black curves coincide with the underlying dashed diabatic potentials $V_{00}$ and $V_{11}$, exchanging diabatic character at each crossing. The displayed energy window extends to $28706\,\mathrm{cm}^{-1}=3.559\,\eV$ and contains 2577 of the 2578 all-parity vibronic levels. The final computed state brackets that ceiling and lies $3.44\,\mathrm{cm}^{-1}$ above it. Each horizontal level is colored by the local $x$-marginalized $S_1$ fraction $\bar\alpha_{S_1,i}(\phi)$. Red is $S_0$-like, blue is $S_1$-like, and purple is mixed.  Vertical dashed lines mark the conical intersections at $\phi=93.30^{\circ}$ and $266.70^{\circ}$. The highlighted levels select $\ket{\text{U}}$, $\ket{\text{C}}$, and $\ket{\text{L}}$. On the left, fixed-diabatic coordinate densities $\rho_n^{(i)}(x,\phi)=|\psi_i^{(n)}(x,\phi)|^2$ are shown for the same three states, with the $S_1$ component above $S_0$. These are components of one vibronic eigenstate. The red and blue components have separate display scales, so color shows spatial support but not relative integrated weight (``sat.'' marks the common percentile cap within each component).}
\label{fig:vibronic_structure}
\end{figure*}
\section{Two-State Two-Mode Model}
\label{sec:model_landscape}

\subsection{System and Bath Hamiltonians}
\label{sec:model_hamiltonians}
Consider a system--bath composite with Hamiltonian
\begin{equation}
\hat H=\hat H_S+\hat H_B+\hat H_{SB},
\label{eq:total_hamiltonian}
\end{equation}
where $\hat H_S$ is the system Hamiltonian (e.g., the electronic and nuclear degrees of freedom of a molecule, specified for retinal below), $\hat H_B$ is the bath Hamiltonian (e.g., a phonon environment and a quantized photon bath of incoherent thermal light), and $\hat H_{SB}$ couples the two subsystems.
For convenience, we focus on a bilinear coupling,
\begin{equation}
\hat H_{SB}=\sum_{\alpha}\hat A_\alpha\otimes\hat B_\alpha,
\label{eq:system_phonon_interaction}
\end{equation}
in which each system operator $\hat A_\alpha$ couples to a bath coordinate $\hat B_\alpha$.
We use the two-state two-mode model introduced below throughout as an illustrative example, though the theory in Sec.~\ref{sec:methods} applies to any vibronic Hamiltonian in the form of Eq.~\eqref{eq:total_hamiltonian}.

\begingroup\spaceskip=3.25pt plus 1.7pt minus 1.45pt
The two-state, two-mode Hamiltonian (2S2M) is a minimal model for retinal photoisomerization that contains two electronic states $\{\Szero,\Sone\}$, with a torsional degree of freedom $\phi\in[-\pi/2,3\pi/2)$ representing the cis--trans isomerization and a tuning coordinate $x\in(-\infty,\infty)$~\cite{hahn00retinal,hahn00emission,balzer03funnel,balzer05retinal,singh24retinal}. The absorption of light by retinal initiates a fast and efficient photochemical reaction, with femtosecond pump--probe measurements establishing completion of the primary torsional isomerization on the order of $\sim100\,\fs$~\cite{schoenlein91vision}. This 2S2M model~\cite{tscherbul14yield,vargas21pareto,chuang21yield} has emerged as a key model for studying the impact of NICs on photochemical quantum yields~\cite{tscherbul15retinal}, dynamics~\cite{axelrod19retinal}, and non-equilibrium steady states~\cite{dodin19ness}. The 2S2M Hamiltonian can be expressed in the diabatic basis as
\par\endgroup
\begin{equation}
\hat H_S
=
\begin{pmatrix}
\hat{T} + V_{00}(x,\phi)&V_{01}(x,\phi)\\
V_{10}(x,\phi)&\hat{T} + V_{11}(x,\phi)
\end{pmatrix},
\label{eq:system_hamiltonian}
\end{equation}
where $\hat T=\hat p_x^2/(2m_x)+\hat p_\phi^2/(2m_\phi)$ is the nuclear kinetic energy operator and $V_{nm}$ is the potential energy expressed in the diabatic basis,
\begin{subequations}
\label{eq:diabatic}
\begin{align}
V_{00}(x,\phi) &= E_0+\frac{W_0}{2}(1-\cos\phi)+\frac{\omega_x}{2}x^2,\\
V_{11}(x,\phi) &= E_1-\frac{W_1}{2}(1-\cos\phi)+\frac{\omega_x}{2}x^2+\kappa x,\\
V_{01}(x,\phi) &= V_{10}(x,\phi)=\lambda x.
\end{align}
\end{subequations}
Fixing the tuning coordinate at $x=0$ gives a one-dimensional cut through the potential energy surfaces along $\phi$. 
On this slice, the diabatic potentials cross at two conical intersections (CIs) at $\phi=93.30^{\circ}$ and $266.70^{\circ}$ in Fig.~\ref{fig:vibronic_structure}. 
Passage through a conical intersection rapidly transfers population between electronic surfaces and is a key step in the photoisomerization reaction~\cite{hahn00retinal,garavelli98path,polli10vision,marsili20retinal}. 
The diabatic states $S_0$ and $S_1$ are fixed electronic labels, independent of nuclear geometry. 
The potential matrix can be re-expressed in the adiabatic basis by diagonalizing the $2\times2$ matrix, $\hat{V}$, at each $(x,\phi)$ to yield,
\begin{equation}
\begin{aligned}
V_{\pm}&=\bar V\pm\sqrt{\Delta^2+V_{01}^2},\\
\bar V&=\frac{V_{00}+V_{11}}{2},
&\Delta&=\frac{V_{00}-V_{11}}{2},
\end{aligned}
\label{eq:adiabatic_surfaces}
\end{equation}
which MASH uses to define its active surfaces.

Each of the two modes, $(x, \phi)$, is coupled bilinearly (Eq.~\eqref{eq:system_phonon_interaction}) to an independent boson bath, through the coupling operators,
\begin{subequations}
\label{eq:retinal_phonon_coupling}
\begin{align}
\hat A_x&=\ket{S_1}\!\bra{S_1}\,x,\\
\hat A_\phi&=\ket{S_1}\!\bra{S_1}(1-\cos\phi).
\end{align}
\end{subequations}
Each bath has an Ohmic spectral density with an exponential cutoff,
\begin{equation}
J_\alpha(\Delta)=\eta_\alpha\Delta
e^{-\Delta/\omega_{c,\alpha}},\qquad \Delta>0,
\label{eq:phonon_spectral_density}
\end{equation}
with coupling strengths $\eta_\alpha$, cutoff energies $\omega_{c,\alpha}$, and bath temperature $T$ given in Table~\ref{tab:system_parameters}.

\begin{table}[!t]
\caption{System and phonon-bath parameters. Energies are reported in eV and the Ohmic coupling strengths $\eta_\alpha$ are dimensionless. Calculations use $\hbar=1$, with corresponding time unit $\hbar/\eV=0.6582119569\,\fs$, using the 2022 CODATA value~\cite{codata22}.}
\label{tab:system_parameters}
\small
\setlength{\tabcolsep}{4pt}
\begin{tabular*}{\columnwidth}{@{\extracolsep{\fill}}llll@{}}
\toprule
Parameter & Value & Parameter & Value\\
\midrule
$E_0$ & $0$ & $E_1$ & $2.48$\\
$W_0$ & $3.60$ & $W_1$ & $1.09$\\
$\omega_x$ & $0.19$ & $\kappa$ & $0.10$\\
$\lambda$ & $0.19$ & $m_x^{-1}$ & $0.19$\\
$m_\phi^{-1}$ & $4.84\times10^{-4}$ & & \\
\midrule
$\eta_x$ & $0.025$ & $\eta_\phi$ & $0.050$\\
$\omega_{c,x}$ & $0.190$ & $\omega_{c,\phi}$ & $0.035$\\
\multicolumn{2}{@{}l}{$T$ (both phonon baths)} & \multicolumn{2}{l@{}}{$298\,\mathrm{K}$} \\
\bottomrule
\end{tabular*}
\end{table}
\subsection{Vibronic eigenstates}
\label{sec:dvr}

Although Eq.~\eqref{eq:system_hamiltonian} is a $2\times2$ matrix in its electronic indices, each entry is an operator on the continuous nuclear coordinates, so $\hat H_S$ acts on $\mathbb C^2\otimes L^2(x,\phi)$ and has a ladder of vibronic eigenstates $\hat H_S\ket i=E_i\ket i$, each pairing a nuclear wavefunction with each diabatic electronic state. We compute these eigenstates on a discrete-variable grid (SI Sec.~\ref{app:cutoff}) and retain a set $\mathcal B$ of 856 positive-parity states at a nominal cutoff of $3\,\eV$ above the ground state as the common basis for Bloch--Redfield (BR) propagation and operator comparison, while MASH trajectories propagate in coordinate space. For eigenstate $i$ $\psi_i^{(n)}(x_\alpha,\phi_\beta)=\braket{S_n,x_\alpha,\phi_\beta}{i}$ is its fixed-diabatic coordinate wavefunction evaluated on the grid, with corresponding DVR coefficient $[C_n]_{(\alpha,\beta),i}=\sqrt{\Delta x\,\Delta\phi}\,\psi_i^{(n)}(x_\alpha,\phi_\beta)$. Its $x$-marginalized weight on electronic state $S_n$ and its local $S_1$ fraction are
\begin{equation}
\begin{aligned}
M_{n,i}(\phi_\beta)
 &=\sum_{\alpha=0}^{N_x-1}
 \left|[C_n]_{(\alpha,\beta),i}\right|^2,\\
\bar\alpha_{S_1,i}(\phi_\beta)
 &=\frac{M_{1,i}(\phi_\beta)}
 {M_{0,i}(\phi_\beta)+M_{1,i}(\phi_\beta)}.
\end{aligned}
\label{eq:figure1_local_character}
\end{equation}
Thus, $\bar\alpha_{S_1,i}=0$ denotes locally pure $S_0$ character, $\bar\alpha_{S_1,i}=1$ denotes locally pure $S_1$ character, and intermediate values denote electronic mixing.

Fig.~\ref{fig:vibronic_structure} connects the potential-energy surfaces to the vibronic spectrum on which the open-system dynamics are constructed.
The lowest states are predominantly $S_0$-like, while the upper spectrum acquires increasing $S_1$ character.
Around the conical intersections, strong mixing makes this electronic character depend on torsional angle.
The optically accessible window consequently contains many closely spaced levels coupled to the ground state by the same coordinate-independent transition-dipole operator. Three representative states are selected from the all-parity eigensystem: state $\ket{\text{L}}$ is the DVR vibronic ground state, $\ket{\text{C}}$ is the eigenstate closest to the mean conical-intersection energy on the $x=0$ slice, and $\ket{\text{U}}$ is chosen such that its energy lies as far below the maximum of $V_+(0,\phi)$ as $\ket{\text{L}}$ lies above the minimum of $V_-(0,\phi)$ (to the nearest available eigenstate). The vibronic ground state $\ket{\text{L}}$ has only $0.275\%$ integrated fixed-diabatic $S_1$ character. Near the conical-intersection energy, $\ket{\text{C}}$ has $57.2\%$ $S_1$ character and substantial weight in both electronic components. The higher state $\ket{\text{U}}$ has $62.5\%$ $S_1$ character and extends over a broad range of torsional angles.

\section{Theory}
\label{sec:methods}

\begin{figure*}[!t]
\includegraphics[width=\textwidth]{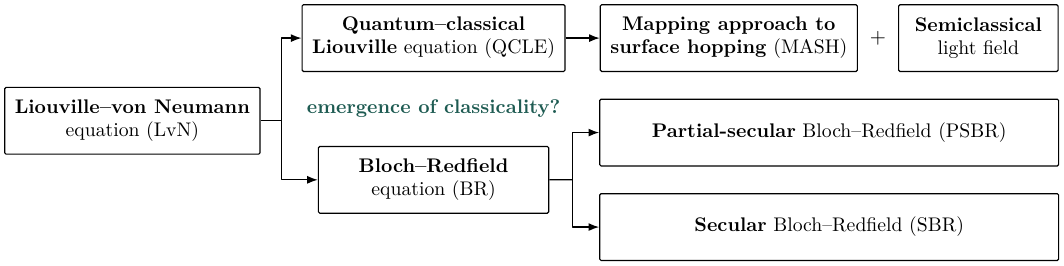}
\caption{Starting from the Liouville--von Neumann equation, a partial Wigner transform over the nuclear degrees of freedom followed by truncation of the resulting Moyal products at first order in $\hbar\Lambda$ yields the QCLE~\cite{kapral99mqc}. MASH propagates electronic mapping variables along classical nuclear trajectories~\cite{mash23}, with a classical Gaussian white-noise field added for incoherent excitation. Tracing out the baths under the Born--Markov approximation gives BR~\cite{breuer02oqs}. For Franck--Condon relaxation, BR retains the full phonon Redfield tensor. Under incoherent radiation, PSBR retains the full nonsecular phonon treatment and applies partial secularization to the radiation term, preserving couplings between optical transitions~\cite{tscherbul15psbr}. SBR applies full secularization to each bath present.}
\label{fig:approximation_routes}
\end{figure*}
To identify the dynamical origin of noise-induced coherences, we compare dynamics generated by quantum master equations and semiclassical methods that start from the same system--bath Hamiltonian, Eq.~\eqref{eq:total_hamiltonian}, but diverge in their approximations of the equations of motion.
The analysis presented in this section is general, and we refer to the 2S2M model from Sec.~\ref{sec:model_landscape} only as an illustrative example to make the discussion concrete.
We further take the system and bath to be initially uncorrelated, $\hat\rho_{\rm tot}(0)=\hat\rho(0)\otimes\hat\rho_B$, with the bath in a stationary reference state $\hat\rho_B$ (here thermal), and assume that $\Tr_B[\hat B_\alpha\hat\rho_B]=0$.
The system and bath together form a closed composite whose exact dynamics obey the Liouville--von Neumann (LvN) equation,
\begin{equation}
\dot{\hat\rho}_{\rm tot}=-\frac{i}{\hbar}\bigl[\hat H,\hat\rho_{\rm tot}\bigr].
\label{eq:lvn}
\end{equation}
This equation is the shared starting point from which approximate master equations and semiclassical dynamics are derived for the reduced density matrix $\hat\rho=\Tr_B\,\hat\rho_{\rm tot}$, which determines all system observables. Two routes lead away from this common starting point (Fig.~\ref{fig:approximation_routes}), applying their approximations in different representations of the density matrix. Tracing out the bath under the Born and Markov approximations yields the Bloch--Redfield equation for $\rhat$ \cite{davies74,alicki07}. The secular approximation is then applied in the eigenbasis of $\hat H_S$. For nondegenerate levels it decouples populations from coherences and reduces the population dynamics to a classical Markov process of independent transitions between energy eigenstates \cite{breuer02oqs,tscherbul15psbr}. Alternatively, we take a partial Wigner transform over the nuclear degrees of freedom to obtain the quantum--classical Liouville equation (QCLE)~\cite{kapral99mqc}, which can be further approximated to obtain MASH~\cite{mash23}. As sketched out in Fig.~\ref{fig:approximation_routes}, whether these two descriptions yield similar coordinate-resolved vibronic motion has potential implications for the emergence of classicality in this setting.

\subsection{Quantum Master Equations}
\label{sec:methods_qme}

\subsubsection{Bloch--Redfield Master Equations}
\label{sec:methods_br}
The Bloch--Redfield (BR) quantum master equations (QMEs) we employ in this work consider a bath consisting of independent phonon and radiation baths, $\hat H_B=\hat H_{\rm ph}+\hat H_{\rm rad}$, with a factorized stationary reference state $\hat\rho_B=\hat\rho_{\rm ph}\otimes\hat\rho_{\rm rad}$.
Both baths couple bilinearly as in Eq.~\eqref{eq:system_phonon_interaction}, so we partition the index $\alpha$ into two sets. For $\alpha\in{\rm ph}$, $\hat A_\alpha$ are system operators, acting on the molecular coordinates and electronic states, that couple to phonon continua with spectral densities $J_\alpha$ (specified for retinal in Sec.~\ref{sec:model_landscape}). For $\alpha\in{\rm rad}$, $\alpha=(\bm k,\lambda)$ labels the wave vector and polarization of a radiation mode, $\hat A_\alpha=\hat{\bm\mu}\cdot\bm e_{\bm k\lambda}$ is the transition dipole projected onto its polarization vector $\bm e_{\bm k\lambda}$, and $\hat B_\alpha=-\hat E_{\bm k\lambda}$ is the electric-field amplitude of that mode. The BR-QME integrates out the bath dynamics under the Born and Markov approximations, leaving an equation of motion  in terms of $\rhat$ only. Partial or full secularization is a further approximation to this equation. We present these approximations sequentially,\footnote{Rigorous derivations perform the three approximations simultaneously \cite{davies74,alicki07,praBR21}.} focusing on their physical interpretation and consequences for the dynamics, and refer the interested reader to the literature for the mathematical details of the derivation \cite{breuer02oqs,tscherbul15psbr}.

First, we restrict our attention to the limit of weak system--bath coupling under the Born approximation. In this limit the system primarily evolves unitarily with respect to $\hat H_S$, undergoing slow bath-induced transitions between its eigenstates on a relaxation timescale $\tau_R$. Meanwhile the bath remains close to its reference state $\hat\rho_B$ at all times. This corresponds to treating $\hat H_{SB}$ to second order in perturbation theory, giving the Born master equation
\begin{subequations}
\label{eq:born_master_equation}
\begin{equation}
\begin{aligned}
\dot{\tilde\rho}(t)
&=-\frac{1}{\hbar^2}\int_0^t\dd s\,
  \Tr_B\Bigl[\tilde H_{SB}(t),\\
&\qquad\bigl[\tilde H_{SB}(s),\tilde\rho(s)\otimes\hat\rho_B\bigr]\Bigr]\\
&=-\frac{1}{\hbar^2}\sum_\alpha\int_0^t\dd s\,\\
&\quad\Bigl\{C_\alpha(t-s)\bigl[\tilde A_\alpha(t),\tilde A_\alpha(s)\tilde\rho(s)\bigr]\\
&\qquad{}-C_\alpha^*(t-s)\bigl[\tilde A_\alpha(t),\tilde\rho(s)\tilde A_\alpha(s)\bigr]\Bigr\},
\end{aligned}
\end{equation}
\begin{equation}
C_\alpha(\tau)=\Tr_B\bigl[\tilde B_\alpha(\tau)\hat B_\alpha\hat\rho_B\bigr],
\label{eq:bath_correlation_function}
\end{equation}
\end{subequations}
where tildes denote the interaction picture with respect to $\hat H_S+\hat H_B$, so that the bath enters the system dynamics only through its correlation functions $C_\alpha$. We have taken $\hat{B}_\alpha$ operators to be uncorrelated for different $\alpha$, which holds for the retinal model we present in Sec.~\ref{sec:model_landscape}.

The resulting equation for $\dot{\tilde\rho}(t)$ retains a memory of its state at earlier times $\tilde\rho(s)$, reflecting the perturbation to the bath dynamics due to its past interaction with the system. These deviations from the reference state $\hat\rho_B$ vanish as $C_\alpha$ decays, over a correlation time $\tau_B$. The Markov approximation assumes $\tau_B\ll\tau_R$, so that the system barely changes while the bath returns to $\hat\rho_B$. Together the Born--Markov approximations give the time-local equation \cite{redfield57,breuer02oqs}
\begin{equation}
\begin{aligned}
\dot{\tilde\rho}(t)
&=-\frac{1}{\hbar^2}\sum_\alpha\int_0^\infty\dd\tau\,\\
&\quad\Bigl\{C_\alpha(\tau)\bigl[\tilde A_\alpha(t),\tilde A_\alpha(t-\tau)\tilde\rho(t)\bigr]\\
&\qquad{}-C_\alpha^*(\tau)\bigl[\tilde A_\alpha(t),\tilde\rho(t)\tilde A_\alpha(t-\tau)\bigr]\Bigr\},
\end{aligned}
\label{eq:markov_master_equation}
\end{equation}
eliminating the time-convolution in Eq.~\eqref{eq:born_master_equation}. Splitting the sum over $\alpha$ into its phonon and radiation parts gives two dissipators,
\begin{equation}
\dot{\tilde\rho}=\tilde{\mathcal L}_{\rm ph}(t)[\tilde\rho]+\tilde{\mathcal L}_{\rm rad}(t)[\tilde\rho],
\label{eq:redfield_general}
\end{equation}
which together form the BR equation. In the eigenbasis $\hat H_S\ket i=E_i\ket i$, with Bohr frequencies $\omega_{ij}=(E_i-E_j)/\hbar$ and interaction-picture density matrix elements $\tilde\rho_{ij}(t)=e^{i\omega_{ij}t}\rho_{ij}(t)$, each dissipator has the same Redfield form with its own tensor,
\begin{equation}
\dot{\tilde\rho}_{ij}(t)=\sum_{kl}\bigl(\mathcal R^{\rm ph}_{ij,kl}+\mathcal R^{\rm rad}_{ij,kl}\bigr)\,e^{i(\omega_{ij}-\omega_{kl})t}\,\tilde\rho_{kl}(t),
\label{eq:redfield_interaction_picture}
\end{equation}
where, for ${\rm b}\in\{{\rm ph},{\rm rad}\}$, the time-independent Redfield tensors are
\begin{equation}
\begin{aligned}
\mathcal R^{\rm b}_{ij,kl}
&=\frac{1}{\hbar}\sum_{\alpha\in{\rm b}}\Bigl\{
  A^\alpha_{ik}A^\alpha_{lj}\bigl(\Gamma^\alpha_{ik}+\Gamma^\alpha_{jl}\bigr)\\
&\quad{}-\sum_n\bigl[
  \delta_{lj}A^\alpha_{in}A^\alpha_{nk}\Gamma^\alpha_{nk}\\
&\qquad\qquad{}+\delta_{ik}A^\alpha_{ln}A^\alpha_{nj}\Gamma^\alpha_{nl}
 \bigr]\Bigr\},
\end{aligned}
\label{eq:redfield_tensor}
\end{equation}
with $A^\alpha_{ij}=\mel{i}{\hat A_\alpha}{j}$, $\Gamma^\alpha_{ij}\equiv\Gamma_\alpha(\hbar\omega_{ij})$ and $\Gamma_\alpha(\Delta)=\hbar^{-1}\operatorname{Re}\int_0^\infty \dd\tau\,e^{-i\Delta\tau/\hbar}C_\alpha(\tau)$ denoting the real part
of the one-sided transform of $C_\alpha$, scaled by $1/\hbar$.\footnote{We neglect the Lamb shift produced by the imaginary part of the one-sided transform, which is expected to be negligible, as discussed in earlier studies of this model~\cite{tscherbul15retinal,dodin19ness}.} In subsequent discussions, we omit the bath superscript ${\rm b}$ where a statement applies to both baths.

\subsubsection{Secular Approximations}
\label{sec:methods_secular}

With all time dependence of the BR equation now contained in explicit phase factors and the density matrix components, we are equipped to apply the secular approximation. In Eq.~\eqref{eq:redfield_interaction_picture}, the Redfield tensors in the energy eigenbasis are time independent, and each coupling between $\tilde\rho_{kl}$ and $\tilde\rho_{ij}$ carries a phase $e^{i(\omega_{ij}-\omega_{kl})t}$ that oscillates at the difference between two Bohr frequencies. The secular approximation asks whether these oscillations with period $2\pi/|\omega_{ij}-\omega_{kl}|$ average to $0$ over the timescale of the relaxation that the corresponding couplings drive. Population couplings $\mathcal{R}_{ii,kk}$ have $\omega_{ii}-\omega_{kk}=0$, so their phases never oscillate, producing a constant population transfer rate. The same argument holds for the terms connecting coherences to themselves, $\mathcal{R}_{ij,ij}$ with $\omega_{ij}-\omega_{ij}=0$. The secular approximation therefore concerns only the couplings between populations and coherences and between different coherences, whose phases oscillate whenever the corresponding Bohr frequencies differ. The full secular approximation holds in the mathematically ideal form of the weak-coupling Born--Markov approximation, the $|\hat{H}_{SB}|\to 0$ limit \cite{davies74,alicki07}. In this limit, $\tau_R \gg 2\pi/|\omega_{ij}-\omega_{kl}|$, for all pairs of non-degenerate transitions $\omega_{ij}\neq\omega_{kl}$. Consequently, the density matrix element $\tilde\rho_{kl}(t)$ in Eq.~\eqref{eq:redfield_interaction_picture} is approximately constant over a period of the oscillating phase factor and thus the corresponding integrated change in $\tilde{\rho}_{ij}$ vanishes,
\begin{equation}
    \label{eq:secular_rwa}
\begin{aligned}
&\int_t^{t+\frac{2\pi}{|\omega_{ij}-\omega_{kl}|}}
 \mathcal{R}_{ij,kl}e^{i(\omega_{ij}-\omega_{kl})s}\tilde\rho_{kl}(s)\,ds\\
&\quad\approx\mathcal{R}_{ij,kl}\tilde{\rho}_{kl}(t)
 \int_t^{t+\frac{2\pi}{|\omega_{ij}-\omega_{kl}|}}e^{i(\omega_{ij}-\omega_{kl})s}\,ds=0,
\end{aligned}
\end{equation}
for all $\omega_{ij}\neq\omega_{kl}$.
The secular Bloch--Redfield (SBR) approximation therefore eliminates all oscillatory terms in the Redfield tensor,
\begin{equation}
\begin{aligned}
&\mathcal R_{ij,kl}\,e^{i(\omega_{ij}-\omega_{kl})t}\approx\mathcal R^{\rm SBR}_{ij,kl}\\
&\quad=
\begin{cases}
\mathcal R_{ij,kl}, & \omega_{ij}=\omega_{kl},\\
0, & \omega_{ij}\neq\omega_{kl},
\end{cases}
\end{aligned}
\label{eq:secular_tensor}
\end{equation}
which removes couplings between populations and coherences of nondegenerate levels, preventing the generation of those coherences from populations and their feedback on population dynamics. Distinct coherences can still couple if they share the same Bohr frequency. As a result, the populations and coherences decouple, leading to a classical rate law for the populations, $\dot p_i=\sum_kW_{i\leftarrow k}\,p_k$, with $W_{i\leftarrow k}=\mathcal R_{ii,kk}=2\sum_\alpha|A^\alpha_{ik}|^2\Gamma_\alpha(\hbar\omega_{ik})/\hbar$ for $i\ne k$, while each coherence decays independently without feeding back into the populations \cite{breuer02oqs}.

For finite coupling, $\tau_R$ is finite and the cancellation fails for nearly degenerate levels where $\tau_R \lesssim 2\pi/|\omega_{ij}-\omega_{kl}|$. In particular, molecular systems like retinal \cite{balzer05retinal} typically have a dense manifold of vibronic states with many pairs of near-degenerate Bohr frequencies and therefore many non-vanishing elements of the Redfield tensor. Partial-secular approaches take a middle ground. They discard the rapidly oscillating terms, e.g. those coupling populations to optical coherences between the ground and excited states, while retaining slowly oscillating terms. The partial secular Bloch--Redfield (PSBR) master equation applies the secular approximation in ``blocks'' of states, $\{I\}$. Each eigenstate is assigned to a block $B(i)\in\{I\}$ with mean energy $\bar E_I$. Eigenstates within the same block are close in energy, with Bohr frequencies $|\omega_{ij}|\ll 2\pi/\tau_R$, while distinct blocks are separated by large gaps in frequency $|\bar\omega_{IJ}|=|\bar E_I-\bar E_J|/\hbar\gg 2\pi/\tau_R$, where $\bar\omega_{IJ}=(\bar E_I-\bar E_J)/\hbar$. The approximation is then applied only to couplings between density-matrix elements whose block frequencies differ, giving
\begin{equation}
\begin{aligned}
&\mathcal R_{ij,kl}\,e^{i(\omega_{ij}-\omega_{kl})t}\approx\mathcal R^{\rm PSBR}_{ij,kl}\,e^{i(\omega_{ij}-\omega_{kl})t}\\
&\quad=
\begin{cases}
\mathcal R_{ij,kl}\,e^{i(\omega_{ij}-\omega_{kl})t}, & \bar\omega_{B(i)B(j)}=\bar\omega_{B(k)B(l)},\\
0, & \bar\omega_{B(i)B(j)}\neq\bar\omega_{B(k)B(l)}.
\end{cases}
\end{aligned}
\label{eq:psbr_tensor}
\end{equation}
PSBR retains Redfield tensor elements coupling populations and intra-block coherences, while inter-block coherences decouple from populations. Intra-block coherences can be driven by populations in any block, not only their own. In particular, an excitation from a ground state $\ket{g}$ to a pair of excited states $\ket{e_1}$, $\ket{e_2}$ where $B(e_1)=B(e_2)\neq B(g)$, couples $\rho_{gg} \leftrightarrow \rho_{e_1e_2}$.

The radiation bath couples the diabatic states through the coordinate-independent (Condon) transition dipole $\hat{\bm\mu}=\bm\mu\,\sx$, with $\sx=\Szero\!\bra{S_1}+\Sone\!\bra{S_0}$. Projection onto the vibronic eigenbasis turns this one electronic operator into many optical transitions. In the electric-dipole and golden-rule approximations \cite{dirac27rad,hilborn82einstein,tscherbul15psbr}, the transition from the vibronic ground state $\ket g$ to $\ket i$, with Condon overlap $d_i=\mel{i}{\sx}{g}$ and frequency $\omega_{ig}=(E_i-E_g)/\hbar$, has the stimulated rate
\begin{equation}
r_i=\bar n\,
\frac{\omega_{ig}^3|\bm\mu|^2|\mel{i}{\sx}{g}|^2}
{3\pi\epsilon_0\hbar c^3},
\label{eq:radiative_rates}
\end{equation}
where $\bar n$ is the band-constant solar-temperature occupation \cite{tscherbul15retinal}. Here $r_i$ is both the absorption and stimulated-emission rate, while $\gamma_i=r_i/\bar n$ is the spontaneous-emission rate \cite{hilborn82einstein,tscherbul15psbr}.

Because $\hat{\bm\mu}=\bm\mu\,\sx$, all optically active vibronic transition dipoles are collinear. In the positive-dipole gauge (SI Sec.~\ref{sec:redfield}), the PSBR radiation source therefore contains cross-transition elements $\sqrt{r_i r_j}$, whereas SBR removes the $i\neq j$ elements by secularization. Here ``partial-secular'' means retaining the cross-transition couplings among populations and coherences within the optically accessed vibronic manifold \cite{tscherbul15psbr,dodin24}, with rapidly rotating matrix elements $\rho_{gi}$ across the large ground--excited energy gap omitted. We treat the retained optical manifold $\mathcal B_{\rm e}$ as one excited block, with no pairwise frequency cutoff. The distinction between secular and partial-secular excitation can then be read directly in collective-operator notation. With the dissipator $\mathcal D[\hat L]\rho=\hat L\rho\hat L^\dagger-\tfrac12\{\hat L^\dagger\hat L,\rho\}$, we use the following collective parallel-dipole PSBR radiation generator \cite{tscherbul15retinal, dodin21review}, with absorption cross rates $\sqrt{r_i r_j}$ for $i\ne j$
\begin{equation}
\label{eq:psbr_radiation_generator}
\begin{aligned}
\mathcal L_{\rm rad}^{\rm PSBR}
&=\mathcal D[\hat L_{\uparrow}]
+\mathcal D[\hat L_{\downarrow}^{\rm stim}]
+\mathcal D[\hat L_{\downarrow}^{\rm sp}],
\\[2pt]
\hat L_{\downarrow}^{\rm stim}
&=\sum_{i\in\mathcal B_{\rm e}}\sqrt{r_i}\ket g\!\bra{i},
\\[2pt]
\hat L_{\uparrow}
&=\sum_{i\in\mathcal B_{\rm e}}\sqrt{r_i}\ket{i}\!\bra g,
\\[2pt]
\hat L_{\downarrow}^{\rm sp}
&=\sum_{i\in\mathcal B_{\rm e}}\sqrt{\gamma_i}\ket g\!\bra{i}.
\end{aligned}
\end{equation}
SBR uses the same $r_i$ and $\gamma_i$ but assigns an independent dissipator to each optical transition. This is precisely the secular limit of Eq.~\eqref{eq:psbr_radiation_generator}, as its population matrix gains $r_i$ for $g\to i$, $\gamma_i+r_i$ for $i\to g$, and the matching diagonal loss terms.

Defining the collective bright vector $\ket{\ell}=\sum_{i\in\mathcal B_{\rm e}}\sqrt{r_i}\ket i$ gives
\begin{subequations}
\label{eq:static_br_sources}
\begin{align}
\mathcal L_{\rm rad}^{\rm PSBR}[\ket g\!\bra g]
&=\ket{\ell}\!\bra{\ell}-R_0\ket g\!\bra g,\\
\mathcal L_{\rm rad}^{\rm SBR}[\ket g\!\bra g]
&=\sum_{i\in\mathcal B_{\rm e}} r_i\ket i\!\bra i-R_0\ket g\!\bra g.
\end{align}
\end{subequations}
where $R_0=\sum_{i\in\mathcal B_{\rm e}}r_i$ is the total absorption rate. The two gain terms have identical diagonal elements $r_i$ in the vibronic eigenbasis and hence the same total pump strength $R_0$. A comparison based only on populations would therefore suggest agreement even though the two sources prepare different coordinate-space densities. The distinction between SBR and PSBR is already explicit in their action on the common ground state. Upon expanding the PSBR source
\begin{equation}
\ket{\ell}\!\bra{\ell}
=\sum_{i\in\mathcal B_{\rm e}} r_i\ket i\!\bra i
+\sum_{\substack{i,j\in\mathcal B_{\rm e}\\ i\ne j}}
 \sqrt{r_i r_j}\ket i\!\bra j,
\label{eq:collective_source_expansion}
\end{equation}
the first sum is exactly the gain retained by SBR, but the second contains the cross-transition coherences produced because the same fluctuating field couples one ground state to several excited levels. Secularization therefore leaves the total injected population unchanged at this instant while changing the operator, and hence the coordinate-space structure, in which that population is placed.

\subsection{Semiclassical Equations of Motion}
\label{sec:methods_SC}

\subsubsection{The Quantum--Classical Liouville Equation}
\label{sec:methods_QCLE}
An alternative route to simplifying the LvN equation of a molecular system, Eq.~\eqref{eq:lvn}, is to apply a semiclassical approximation to the nuclei while retaining the full quantum character of the electronic degrees of freedom. We begin the semiclassical approximation by performing a partial Wigner transform over the nuclear degrees of freedom, while the electronic degrees of freedom remain operators \cite{kapral99mqc}.
For an operator $\hat O$ on the full Hilbert space, the transform is
\begin{equation}
\hat O_W(\bm R,\bm P)=\int\dd\bm Z\,e^{i\bm P\cdot\bm Z/\hbar}\mel{\bm R-\bm Z/2}{\hat O}{\bm R+\bm Z/2},
\label{eq:partial_wigner}
\end{equation}
which maps the nuclear part of $\hat O$ to a function of the phase-space variables $(\bm R,\bm P)$ and leaves an operator in the electronic space. These phase-space variables include the coordinates and momenta of any explicit nuclear degrees of freedom in the system as well as any degrees of freedom in the bath. Here the bath refers to the phonon modes, the radiation field is treated by a separate semiclassical approximation, introduced in Sec.~\ref{sec:methods_mash_radiation}.

Applying the partial Wigner transform to Eq.~\eqref{eq:lvn} gives an exact equation of motion for $\hat\rho_W$, the partial Wigner transform of $\hat\rho_{\rm tot}$ \cite{kapral99mqc},
\begin{equation}
\begin{aligned}
\partial_t\hat\rho_W
&=-\frac{i}{\hbar}\Bigl(\hat H_W\,e^{i\hbar\Lambda/2}\,\hat\rho_W
 -\hat\rho_W\,e^{i\hbar\Lambda/2}\,\hat H_W\Bigr),\\
\Lambda
&=\overleftarrow{\nabla}_{\bm R}\cdot\overrightarrow{\nabla}_{\bm P}
 -\overleftarrow{\nabla}_{\bm P}\cdot\overrightarrow{\nabla}_{\bm R},
\end{aligned}
\label{eq:moyal_equation}
\end{equation}
where the exponentials generate a series in $\hbar\Lambda$ (a dimensionless operator).
Truncating the exponentials at first order in $\hbar\Lambda$ yields the QCLE \cite{kapral99mqc},
\begin{equation}
\begin{aligned}
\partial_t\hat\rho_W
&=-\frac{i}{\hbar}\bigl[\hat H_W,\hat\rho_W\bigr]\\
&\quad{}+\frac12\Bigl(\{\hat H_W,\hat\rho_W\}-\{\hat\rho_W,\hat H_W\}\Bigr),
\end{aligned}
\label{eq:qcle}
\end{equation}
where $\{\cdot,\cdot\}$ is the Poisson bracket in $(\bm R,\bm P)$. 
The QCLE is exact for harmonic modes coupled linearly to the electronic states, i.e., modes whose potential is only displaced, not reshaped, between electronic states \cite{kapral99mqc,mackernan02spinboson}, indicating that the first-order term in $\hbar\Lambda$ contains both the classical dynamics of the nuclei and all quantum effects for harmonic systems. The neglected terms therefore describe the quantum effects of nuclear dynamics that are generated by the anharmonicity of the potential or by changes in its curvature between electronic states.

\subsubsection{Semiclassical Radiative Bath}
\label{sec:methods_mash_radiation}
 
The radiation field, a continuum of massless photon modes, presents difficulties for the explicit trajectory treatment we leverage for phonons, since maintaining detailed balance in mixed quantum--classical dynamics is nontrivial~\cite{bedoya14thermal, lawrence24mash, layton26secondlaw} and zero-point energy leakage from Wigner-sampled high-frequency photon modes can lead to artificial heating~\cite{asnaashari26hybrid, janos25initial, smorka26}. We therefore replace the electric-field operator in the dipole coupling $-\hat{\bm\mu}\cdot\hat{\bm E}$ by a classical, Gaussian stochastic field with delta-correlated (white-noise) time correlations, with implementation details provided in SI Sec.~\ref{sec:white_noise}. An earlier semiclassical treatment showed that incoherent excitation can generate noise-induced coherences~\cite{grinev15turnon}. As in that work, we omit spontaneous emission in the model we consider because relaxation on our timescales is dominated by phonon-driven processes.

\subsubsection{Origin of Coherences}
\label{sec:methods_mechanism}
To identify which degrees of freedom the coherences originate from, we write Eq.~\eqref{eq:moyal_equation} element by element in the diabatic basis of Eq.~\eqref{eq:system_hamiltonian}, where $W_{nm}(\bm R,\bm P)=\mel{S_n}{\hat\rho_W}{S_m}$ are the electronic matrix elements of the partial Wigner transform $\hat\rho_W$, and $W_{01}=W_{10}^*$.
We note that the electronic coherences we consider are distinct from the vibronic NICs, representing only the coherences carried in the electronic and not nuclear degrees of freedom.
The phase-space variables $(\bm R,\bm P)$ include the coordinates and momenta of the phonon bath modes as well as those of the molecule.
For real diabatic potentials $V_{nm}(\bm R)$, the exact equations of motion are
\begin{subequations}
\label{eq:wigner_elements}
\begin{align}
\partial_t W_{11}&=\mathcal TW_{11}-\frac{i}{\hbar}\bigl(V_{11}^{+}-V_{11}^{-}\bigr)W_{11}\nonumber\\
&\quad{}-\frac{i}{\hbar}\bigl(V_{01}^{+}W_{01}-V_{01}^{-}W_{10}\bigr),
\label{eq:wigner_elements_upper}\\
\partial_t W_{00}&=\mathcal TW_{00}-\frac{i}{\hbar}\bigl(V_{00}^{+}-V_{00}^{-}\bigr)W_{00}\nonumber\\
&\quad{}-\frac{i}{\hbar}\bigl(V_{01}^{+}W_{10}-V_{01}^{-}W_{01}\bigr),
\label{eq:wigner_elements_lower}\\
\partial_t W_{10}&=\mathcal TW_{10}-\frac{i}{\hbar}\bigl(V_{11}^{+}-V_{00}^{-}\bigr)W_{10}\nonumber\\
&\quad{}-\frac{i}{\hbar}\bigl(V_{01}^{+}W_{00}-V_{01}^{-}W_{11}\bigr),
\label{eq:wigner_elements_coherence}
\end{align}
\end{subequations}
where $\mathcal T=-\sum_j(P_j/m_j)\,\partial_{R_j}$ describes the transport of the Wigner function along the momentum field and the operator-valued functions $V_{nm}^{\pm}=V_{nm}\bigl(\bm R\pm\tfrac{i\hbar}{2}\nabla_{\bm P}\bigr)$ are defined by their Taylor series about $\bm R$.
Populations and coherences of electronic states couple only through the diabatic coupling $V_{01}^{\pm}$.

Whenever the system--bath coupling operators are diagonal in the electronic diabatic basis, as is the case for Eq.~\eqref{eq:retinal_phonon_coupling}, the phonon baths contribute only to the diagonal potentials $V_{00}$ and $V_{11}$ and not the diabatic coupling $V_{01}$.
The baths therefore do not generate electronic coherence directly.
Instead, they modify the motion of the nuclei on the $S_0$ and $S_1$ manifolds, and where their contributions to $V_{11}$ and $V_{00}$ differ, they produce a fluctuating energy gap that dephases electronic coherences in Eq.~\eqref{eq:wigner_elements_coherence}.
The restriction applies only to coherence between electronic states, and does not preclude the baths from contributing to nonclassical features of the nuclear motion through the state-dependent forces they exert.
In the 2S2M model, the coupling operators are proportional to $\ket{S_1}\!\bra{S_1}$, so the baths enter $V_{11}$ alone, directly affecting only the population dynamics on $S_1$ and the dephasing of electronic coherences.
In the vibronic eigenbasis, the same local action appears as couplings between populations and coherences, which the secular approximation removes.
Applying the secular approximation to the phonon baths is therefore an aggressive approximation that does not act on the generation of electronic coherences, which the baths do not drive directly, but instead modifies the impact of the baths on the nuclear motion on each electronic manifold.

First, we consider an idealized impulsive excitation using Eq.~\eqref{eq:wigner_elements}.
Franck--Condon excitation places the nuclear Wigner function of the cis ground state on $S_1$, so that the $S_0$ population and thus electronic coherences vanish initially, $W_{00}=W_{10}=0$.
An idealized impulsive excitation therefore generates no electronic coherence because no amplitude remains on $S_0$.
The coherence $W_{10}$ is instead generated by the last term of Eq.~\eqref{eq:wigner_elements_coherence}, in which the diabatic coupling $V_{01}^{-}$ acts on the newly generated $S_1$ population.

Next, we consider continuous incoherent excitation by the white-noise field of Sec.~\ref{sec:methods_mash_radiation}, with $\langle E(t)E(t')\rangle=2D\,\delta(t-t')$ for the field component along $\bm\mu$.
Averaging over the field adds the term $-(D/\hbar^2)[\hat\mu,[\hat\mu,\hat\rho_{\rm tot}]]$ to Eq.~\eqref{eq:lvn}.
Under the Condon approximation, the transition dipole operator is coordinate-independent, $\hat{\bm\mu}=\bm\mu\,\sx$.
Therefore, the added term contains no nuclear operators, and its partial Wigner transform is exact,
\begin{equation}
\begin{aligned}
\partial_tW_{11}\big|_{\rm rad}&=\Gamma_{\rm rad}\,(W_{00}-W_{11}),\\
\partial_tW_{00}\big|_{\rm rad}&=\Gamma_{\rm rad}\,(W_{11}-W_{00}),\\
\partial_tW_{10}\big|_{\rm rad}&=-\Gamma_{\rm rad}\,(W_{10}-W_{01}),
\end{aligned}
\label{eq:wigner_radiation}
\end{equation}
with $\Gamma_{\rm rad}=2D|\bm\mu|^2/\hbar^2$.
The field therefore transfers population between $S_0$ and $S_1$ at fixed $(\bm R,\bm P)$ and couples $W_{10}$ only to its conjugate.
Incoherent excitation thus generates no electronic coherence from population, because averaging over the random phase of the field causes the electronic population $\to$ electronic coherence generating term to vanish.
For a coordinate-dependent dipole, $\bm\mu$ is replaced by operator-valued functions $\bm\mu^{\pm}$ and the transfer is no longer local in $\bm P$, but populations and coherences remain uncoupled.
Although the reasons differ, incoherent excitation, like impulsive excitation, produces no electronic coherence. 
The coherence $W_{10}$ is instead generated by the diabatic coupling acting on the promoted population.

\subsubsection{The Mapping Approach to Surface Hopping}
\label{sec:methods_mash}

MASH is an efficient method for approximating the QCLE that exactly reproduces its dynamics to first order in time \cite{mash23}. In this section, we focus on a conceptual description of MASH and the physical approximations it entails, with technical details of our implementation provided in the SI Sec.~\ref{sec:mash}. MASH represents the QCLE by an ensemble of independent trajectories, each carrying classical nuclear coordinates and momenta together with a coherently evolving electronic state. The electronic state is represented by a unit spin vector $\bm S$ in the adiabatic basis of the instantaneous nuclear geometry, which evolves under the electronic Hamiltonian and accumulates the relative phase of the two adiabatic states along the trajectory. The nuclei move on a single adiabatic surface, selected by the sign of the spin component $S_z$,
\begin{equation}
\mathcal A(\bm S)=\begin{cases}+,&S_z>0,\\-,&S_z<0,\end{cases}
\label{eq:mash_active_surface}
\end{equation}
and when $S_z$ changes sign the trajectory hops to the other surface if energetically allowed, with its momentum rescaled along the nonadiabatic coupling vector to conserve energy. Initial nuclear and bath variables are sampled from the Wigner distribution of the initial state, and observables are obtained from weighted trajectory averages (SI Sec.~\ref{sec:mash}). In the QCLE, a nuclear distribution in an electronic superposition evolves under the forces of both adiabatic surfaces simultaneously. In MASH, the nuclei of each trajectory feel the force of only one surface at a time, so MASH departs from the QCLE beyond first order in time \cite{mash23}. In MASH, each trajectory retains the local exchange between populations and coherences, but the momentum change that accompanies the exchange is applied as a rescaling at a hop, so that coherence between nuclear distributions on different electronic states is not retained. MASH also imposes a preferred basis, the electronic adiabatic states, much as the secular approximation singles out the eigenbasis of $\hat H_S$.

In our treatment, MASH evaluates the response to first order in the light intensity through paired gain and loss branches along each trajectory (SI Sec.~\ref{sec:white_noise}), where the stochastic field gives equal local rates for absorption and stimulated emission.

\subsubsection{Explicit phonon bath}
\label{sec:methods_mash_phonons}

While the BR equations treat the phonon bath as a continuum, characterized by its spectral density and correlation functions, MASH explicitly propagates the positions and momenta of individual bath degrees of freedom.
Therefore, the continuous phonon modes must be represented by discrete harmonic modes,
\begin{equation}
\begin{aligned}
H_{{\rm bath},\alpha}&=\sum_k\biggl[
 \frac{P_{\alpha k}^2}{2}+\frac{\omega_{\alpha k}^2Q_{\alpha k}^2}{2}\\
&\quad{}+c_{\alpha k}\hat A_\alpha Q_{\alpha k}
 +\frac{c_{\alpha k}^2\hat A_\alpha^2}{2\omega_{\alpha k}^2}\biggr],
\end{aligned}
\label{eq:discrete_phonon_hamiltonian}
\end{equation}
where the last term is a counterterm that prevents the bath from shifting the molecular potentials. The frequencies $\omega_{\alpha k}$ and couplings $c_{\alpha k}$ are selected to provide an accurate discrete representation of $J_\alpha$, and initial bath coordinates and momenta are sampled from the thermal Wigner distribution of each mode (SI Sec.~\ref{sec:mash}). Fig.~\ref{fig:phonon_discretization_convergence} in SI Sec.~\ref{app:phonon_discretization} shows how the cumulative reorganization energy approaches the continuum result as the number of modes per bath is increased. Since the phonons are directly propagated rather than traced out, the semiclassical methods we consider here are free of the Born, Markov, and secular approximations for the phonons, retaining bath memory and the back-action of the molecule on the bath. MASH thus shares the molecular surfaces, coupling functions, phonon spectral densities, and temperature of the BR calculations, but propagates dynamics under a different set of approximations. 

\subsection{Diabatic Densities \& Quantum Yield}
\label{sec:observables}

To compare methods in the coordinate representation, we use the fixed-diabatic density
\begin{equation}
\begin{aligned}
\rho_n(x,\phi,t)
&=\Tr\!\left[\delta(x-\hat x)\delta_{2\pi}(\phi-\hat\phi)
\ket{S_n}\!\bra{S_n}\rhat(t)\right],
\\
P_n(t)&=\int\!\dd x\,\dd\phi\,\rho_n(x,\phi,t),
\end{aligned}
\label{eq:population_density}
\end{equation}
where $\delta_{2\pi}$ is the periodic delta function and $P_n(t)$ is the population of diabatic state $S_n$.
MASH obtains these densities by histogramming trajectories with its weighted two-state estimator (SI Sec.~\ref{sec:mash}), while BR reconstructs them from the density matrix and the eigenfunctions $\psi_i^{(n)}$ of Sec.~\ref{sec:dvr},
\begin{equation}
\begin{aligned}
\rho_n(x_\alpha,\phi_\beta,t)
&=\operatorname{Re}\!\sum_{i,j=1}^{N}\rho_{ij}(t)\,\\
&\quad\psi_i^{(n)}(x_\alpha,\phi_\beta)\,
\psi_j^{(n)*}(x_\alpha,\phi_\beta),
\end{aligned}
\label{eq:dynamic_br_reconstruction}
\end{equation}
with $N=856$ retained states. As a single global descriptor, we define the cis--trans quantum yield
\begin{equation}
Y(t)=\frac{P_{{\rm trans},S_1}(t)}
{P_{{\rm cis},S_0}(t)+P_{{\rm trans},S_1}(t)},
\label{eq:quantum_yield}
\end{equation}
where $P_{{\rm cis},S_0}$ and $P_{{\rm trans},S_1}$ integrate $\rho_0$ and $\rho_1$ over cis ($|\widetilde\phi|<\pi/2$) and trans ($|\widetilde\phi|>\pi/2$) windows of the torsional angle $\widetilde\phi\in[-\pi,\pi)$ measured from the cis geometry, and the denominator conditions the yield on population in these windows.
Under incoherent excitation, the yield is further conditioned on the radiatively prepared population: BR uses the normalized excited block $\Pi_{\rm e}\rho\Pi_{\rm e}/\Tr(\Pi_{\rm e}\rho\Pi_{\rm e})$, with $\Pi_{\rm e}=\hat I-\ket g\!\bra g$, and MASH uses only the gain branch of its radiative response (SI Sec.~\ref{sec:white_noise}).

\begin{figure*}[!t]
\includegraphics[width=\textwidth]{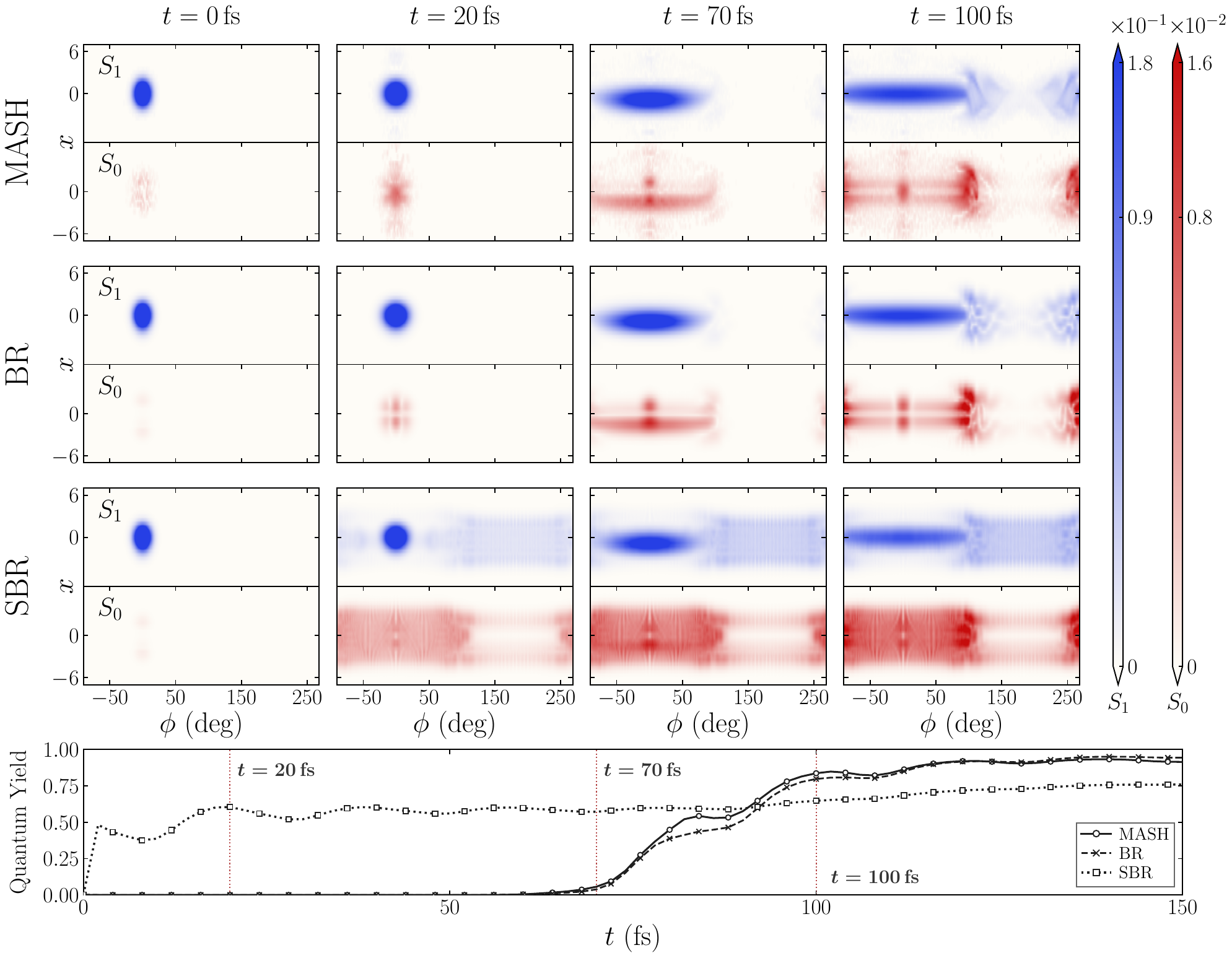}
\caption{Franck--Condon phonon-bath dynamics with rows showing MASH, BR (full nonsecular phonon tensor), and SBR (secular phonon tensor). Columns show fixed-diabatic densities at $0$, $20$, $70$, and $100\,\fs$, with $S_1$ stacked above $S_0$.  One blue scale is shared by all $S_1$ maps and one red scale by all $S_0$ maps.  The lower panel shows the yield of Eq.~\eqref{eq:quantum_yield} through $150\,\fs$. The red dotted guides mark the four density snapshots.  Circles, crosses, and squares denote MASH, BR, and SBR. BR and SBR start from the identical FC density of Eq.~\eqref{eq:br_fc_launch} while MASH samples the corresponding nuclear Wigner packet. At the intermediate snapshots, MASH and BR retain the displaced $S_1$ structure and similar yield onset, whereas SBR gives a broader packet and earlier trans-side response.}
\label{fig:fc_dynamics}
\end{figure*}

\section{Numerical Results}
\subsection{Franck--Condon Excitation}
\label{sec:fc_history}
We first consider the dynamics that follow FC excitation.
We compare MASH with two Bloch--Redfield calculations: BR, which uses the full nonsecular phonon tensor, and its secular counterpart, SBR. Vertical FC excitation starts with the harmonic nuclear ground-state wavefunction at the cis minimum, $\ket{g_{\rm cis}}$, and promotes it to $S_1$, giving $\ket{\chi_{\rm FC}}=\ket{S_1}\otimes\ket{g_{\rm cis}}$.
For BR and SBR, we use its normalized projection onto the truncated vibronic eigenbasis, $\mathcal B$,  defined in Sec.~\ref{sec:dvr}, so that
\begin{subequations}
\label{eq:fc_preparation}
\begin{align}
\rho_{\rm FC}&=\frac{
\Pi_{\mathcal B}\ket{\chi_{\rm FC}}\!\bra{\chi_{\rm FC}}\Pi_{\mathcal B}
}{\bra{\chi_{\rm FC}}\Pi_{\mathcal B}\ket{\chi_{\rm FC}}},
\label{eq:br_fc_launch}\\
\Pi_{\mathcal B}&=\sum_{i\in\mathcal B}\ket{i}\!\bra{i},
\label{eq:retained_projector}
\end{align}
\end{subequations}
a pure state with maximal coherences for the given populations in the vibronic eigenbasis~\cite{hahn00retinal}.
MASH represents the same physical preparation by sampling initial phase-space points from the Wigner distribution of $\ket{g_{\rm cis}}$, which reproduces its coordinate and momentum distributions.
The initial electronic projector is recovered by averaging the preparation-weighted population and coherence estimators over uniformly sampled auxiliary spin variables as described in SI Sec.~\ref{sec:mash}, Eqs.~\eqref{eq:mannouch_correlation_weights} and~\eqref{eq:mash_inverse_wigner_estimator}. 
After this vertical excitation, the system evolves in the absence of radiation, coupled only to the two phonon baths.
BR retains all terms that the $x$ and $\phi$ baths generate in the tensor of Eq.~\eqref{eq:redfield_tensor}, irrespective of the differences between their Bohr frequencies, whereas SBR applies full secularization to the same phonon tensor.
In SBR, the populations therefore obey a closed rate equation, while the initial coherences evolve independently.
The secular approximation thus does not set the vibronic coherences created by the excitation to zero, but decouples them from the populations.
\begin{figure*}[!p]
\setlength{\abovecaptionskip}{2pt}
\includegraphics[width=\textwidth]{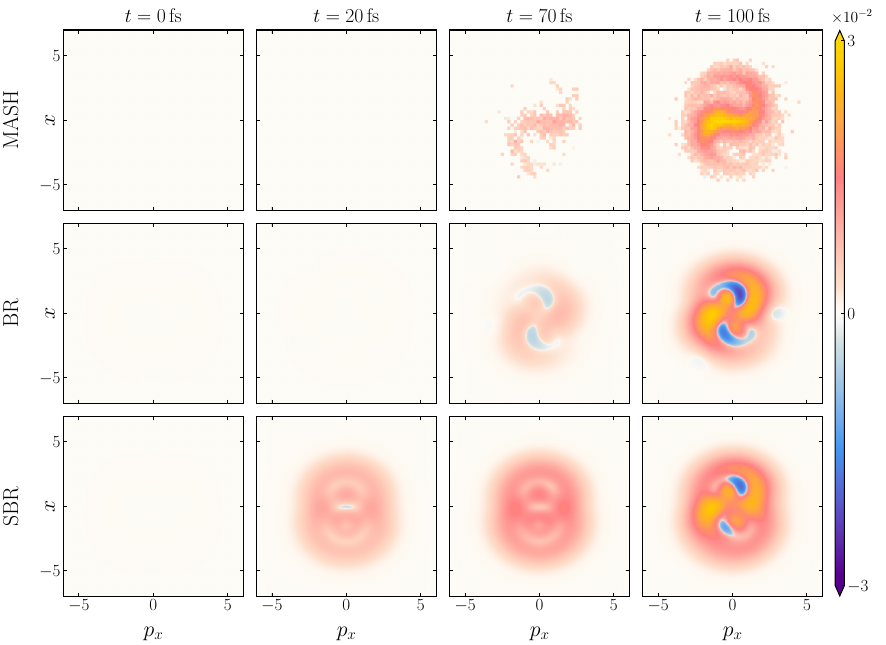}
\caption{Tuning-mode nuclear Wigner distribution $\mathcal W_x(\phi,x,p_x;t)$ following Franck--Condon excitation at $\phi=266.70^\circ$. We sum the two diabatic contributions and integrate over $p_\phi$. Rows and times follow Fig.~\ref{fig:fc_dynamics}. All panels share a symmetric, nonlinear color scale. Blue marks regions of Wigner negativity, a signature of nonclassicality.}
\label{fig:wigner_fc_ci}
\par\medskip
\includegraphics[width=\textwidth]{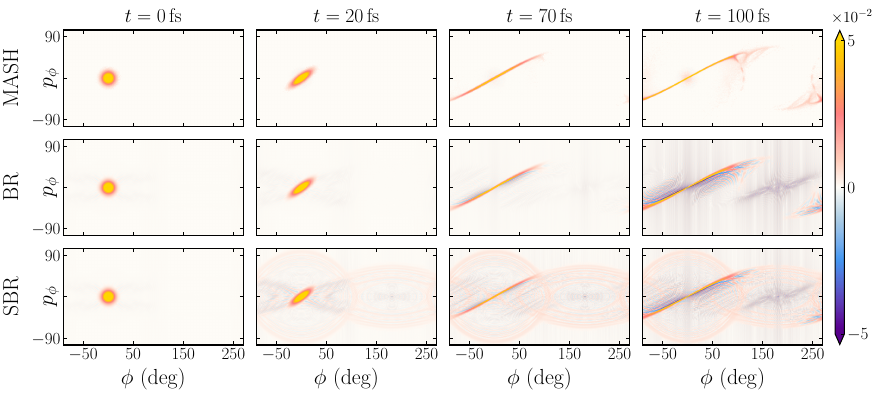}
\caption{Torsional nuclear Wigner distribution $\mathcal W_\phi(\phi,x,p_\phi;t)$ following Franck--Condon excitation at $x=0$. Rows, times and colors follow Fig.~\ref{fig:wigner_fc_ci}, with $p_\phi$ in units of $\hbar$ and shared color limits.}
\label{fig:wigner_fc_torsion}
\end{figure*}

As shown in Fig.~\ref{fig:fc_dynamics}, all three calculations begin from a compact FC wavepacket at the torsional maximum of $S_1$ (Fig.~\ref{fig:vibronic_structure}).
The MASH and BR coordinate densities agree closely at all times shown, spreading gradually along the torsional degree of freedom until they reach the conical intersections (CIs) after $\sim70\,\fs$.
Density then begins to enter the trans region on $S_1$ and to transfer to $S_0$, and the quantum yields plateau after $\sim100\,\fs$ as a metastable cis--trans mixture forms~\cite{axelrod18sun,axelrod19retinal,pra20thermo}, consistent with ultrafast measurements of retinal photoisomerization \cite{schoenlein91vision}.
In contrast, SBR delocalizes much more quickly, populating the trans well within $\sim20\,\fs$, before the MASH and BR wavepackets have even spread across the cis region.
The same contrast appears in the quantum yield, which remains close to zero in MASH and BR until the wavepacket reaches the CIs, while SBR unphysically shows a near-instantaneous yield of $\sim50\%$.
Since BR and SBR start from the same density matrix, their differences isolate the effect of secularizing the phonon tensor, showing the distortion of nuclear dynamics predicted in Sec.~\ref{sec:methods_mechanism}.
A semiclassical trajectory method and a nonsecular quantum master equation thus agree on dynamics that the secular approximation does not capture due to its approximation of the phonon--nuclear coupling.

We next examine these dynamics in phase space, using the Wigner functions to identify any nonclassical nuclear dynamics, where the Wigner function can become negative.
For all nuclear Wigner distributions presented here, we trace over the electronic degrees of freedom, summing the diagonal $S_0$ and $S_1$ blocks while retaining the nuclear coherences within each block~\cite{hahn19phonon,mash23} (SI Sec.~\ref{sec:si_wigner}).
Figure~\ref{fig:wigner_fc_ci} shows the tuning mode at the second CI.
In MASH and BR, the distribution remains empty until the wavepacket arrives at $\sim70\,\fs$, and by $100\,\fs$ both methods develop a similar S-shaped structure.
In SBR, a broad distribution already fills the CI at $20\,\fs$.
The methods also differ in the sign of the distribution.
BR and SBR both develop regions of negative weight, a signature of nonclassicality, whereas the MASH distribution remains positive.
This difference is consistent with MASH's independent trajectories, which do not retain coherence between nuclear branches on different electronic states.
At the cis minimum, where the diabatic states are well separated in energy, all three distributions remain predominantly positive (SI Fig.~\ref{fig:wigner_fc_cis}).

Figure~\ref{fig:wigner_fc_torsion} resolves the torsional motion in the torsional phase space $(\phi,p_\phi)$ at $x=0$, using an angular Wigner transform~\cite{berry77wigner} (SI Sec.~\ref{sec:si_wigner}).
As seen in the spatial density dynamics of Fig.~\ref{fig:fc_dynamics}, all three methods begin from a compact distribution centered at the cis geometry with zero mean torsional momentum.
The torsional force on $S_1$, $-\partial_\phi V_{11}=(W_1/2)\sin\phi$, grows with displacement from the maximum, so the outer parts of the wavepacket accelerate faster in all three methods.
The distributions therefore tilt by $20\,\fs$, stretching into a narrow diagonal ridge by $70\,\fs$.
SBR reproduces this ridge, but superimposes it on a delocalized background that spans both the cis and trans regions from $20\,\fs$ onward.
This erroneous delocalized background of the SBR Wigner function arises due to the suppression of NICs that would be generated by the phonon-induced relaxation.
While the dynamics should yield localized coherent superpositions as it relaxes, the decoupling of populations and coherences instead causes the SBR dynamics to populate an increasingly incoherent mixture of delocalized eigenstates, as the coherences initially present in $\rho_{\mathrm{FC}}$ slowly decay.
This background accounts for the premature trans density in Fig.~\ref{fig:fc_dynamics}.
By $100\,\fs$, the ridge reaches the CIs and branches into the trans region.
In BR and SBR, alternating fringes of positive and negative weight accompany the ridge, whereas MASH reproduces the ridge and its branching without the fringes.

\begin{figure*}[!t]
\includegraphics[width=\textwidth]{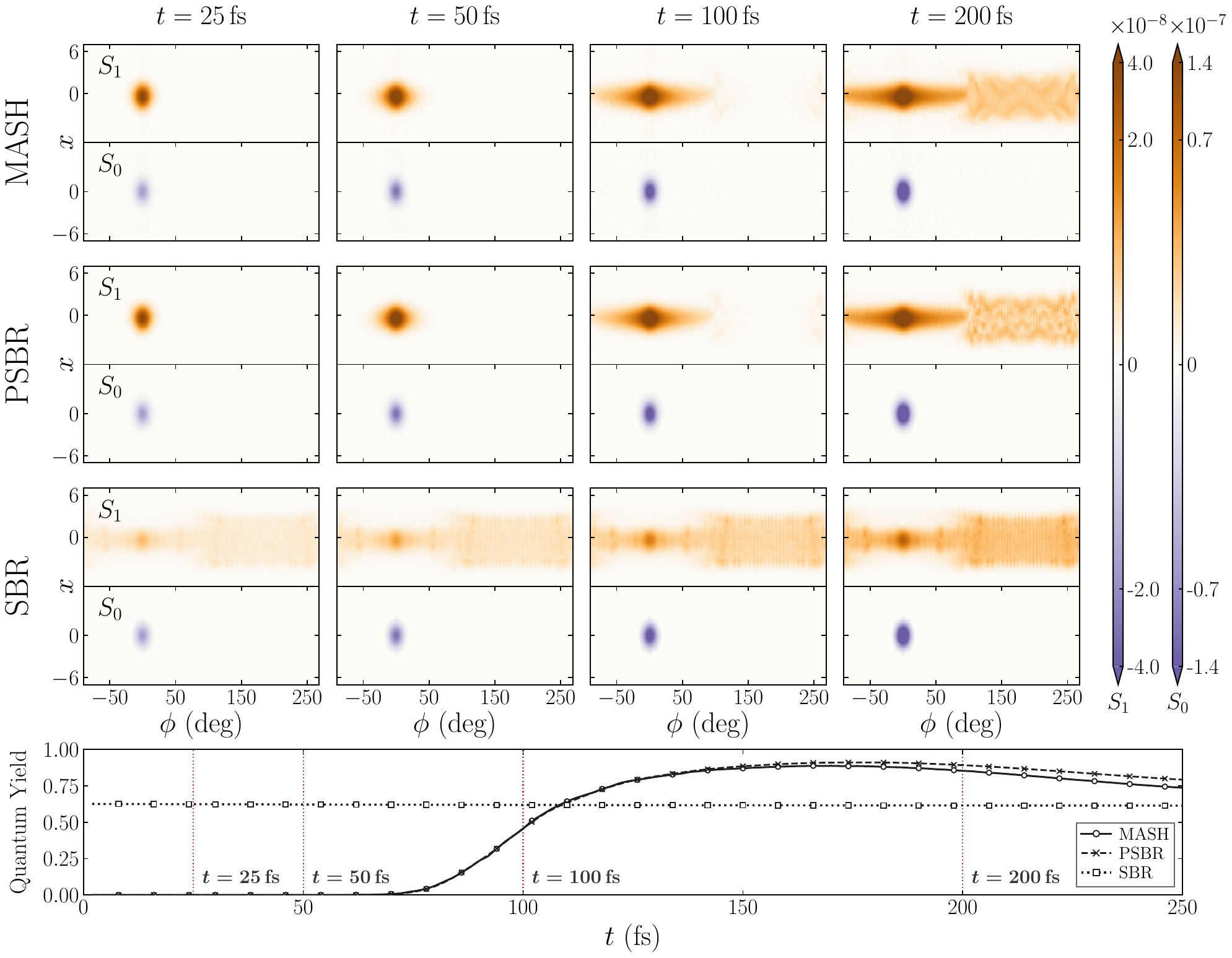}
\caption{Ground-state incoherent-radiation response with rows showing MASH/PSBR/SBR and columns showing responses at $25$, $50$, $100$, and $200\,\fs$. Each panel is the direct response
$\delta\rho_n^{\rm rad}$ about its method's ground preparation (vanishing at $t=0$). SBR and PSBR share the exact vibronic ground state while MASH uses a harmonic Wigner approximation. SBR and PSBR differ in that for the latter the optical source generates vibronic coherences (Eq.~\eqref{eq:static_br_sources}), while MASH uses the response to white noise described by Eq.~\eqref{eq:paired_source}. Positive $S_1$ gain is orange and negative $S_0$ depletion is purple, with one fixed scale for each sheet. The lower panel shows the conditioned yield through $250\,\fs$.  Symbols match Fig.~\ref{fig:fc_dynamics}, and red dotted guides mark the four snapshots.}
\label{fig:gs_radiative_isolate}
\end{figure*}

\subsection{Continuous Incoherent Excitation}
\label{sec:radiative_history}
FC excitation represents the impulsive limit of coherent pulsed excitation, in which phase information is encoded in the exciting field.
We now consider the opposite limit of continuous incoherent excitation, where the phase information of the exciting field is randomized.
We compare MASH with PSBR, which retains the coherences that the light and phonon baths generate within the excited manifold, and SBR, which applies full secularization to both baths.

The PSBR and SBR simulations start from the vibronic ground state $\ket g$.
We project the phonon coupling operators onto the excited manifold with $\Pi_{\rm e}=\hat I-\ket g\!\bra g$, so that $\ket g$ is stationary in the absence of light~\cite{balzer05retinal,tscherbul15retinal}.
MASH starts from the corresponding harmonic Wigner distribution at the cis minimum, with the electronic subsystem in the lower adiabatic state~\cite{mannouch24coherence} and thermal phonons (SI Sec.~\ref{sec:mash}).
The light is switched on at $t=0$ and is stationary thereafter, in contrast to the slowly modulated sources considered in earlier work~\cite{prxQ21, dodin16time, dodin19ness}.

\begin{figure*}[!t]
\includegraphics[width=\textwidth]{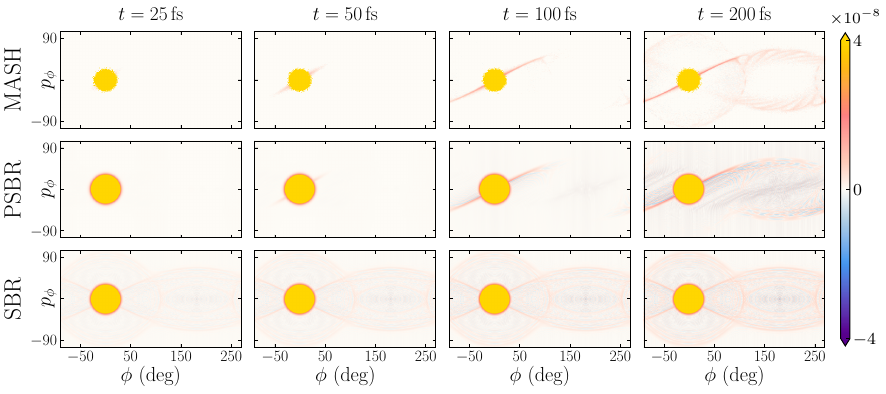}
\caption{Torsional nuclear Wigner distribution $\mathcal W_\phi(\phi,x,p_\phi;t)$ of the full illuminated state under continuous incoherent excitation at $x=0$, including the optical ground contribution. Rows show MASH, PSBR, and SBR. Columns show the same four times as Fig.~\ref{fig:gs_radiative_isolate}. Axes follow Fig.~\ref{fig:wigner_fc_torsion}. All panels share a symmetric, nonlinear color scale.}
\label{fig:wigner_rad_torsion}
\end{figure*}

We use $|\bm\mu|=10$~D~\cite{hoki11retinal,tscherbul15retinal} and, following Ref.~\cite{tscherbul15retinal}, a constant occupation $\bar n=[\exp(E_{\rm ref}/k_{\rm B}T_{\rm rad})-1]^{-1}=3.8\times10^{-3}$ for all transitions, with $E_{\rm ref}=2.8\,\eV$ and $T_{\rm rad}=5.83\times10^3$~K.
Including transitions to all 855 excited states in $\mathcal B_{\rm e}=\mathcal B\setminus\{g\}$ gives the same total absorption rate, $R_0=9.48427\times10^{-10}\,\fs^{-1}$, in PSBR and SBR.
MASH instead evaluates the absorption rate locally at each nuclear geometry and redraws the auxiliary spin upon excitation~\cite{mash23,vavrin25mash} (SI Sec.~\ref{sec:white_noise}).
Because only a fraction $\sim10^{-7}$ of the population is excited within $200\,\fs$, we examine the change in density induced by the light.
For PSBR and SBR, this response is
\begin{equation}
\delta\rhat_{\rm BR}^{\rm rad}(t)
=\rhat_{\rm BR}^{\rm ph+rad}(t)-\ket g\!\bra g,
\label{eq:direct_radiative_response}
\end{equation}
while MASH evaluates the corresponding first-order response directly through Eq.~\eqref{eq:paired_source}.

As shown in Fig.~\ref{fig:gs_radiative_isolate}, MASH and PSBR again agree closely.
In both methods, the light places density on $S_1$ in a compact wavepacket at the cis geometry, consistent with the local action of the field derived in Sec.~\ref{sec:methods_mechanism}.
The density then spreads along the torsion, reaching the CIs by $100\,\fs$ and filling the trans region by $200\,\fs$.
Unlike FC excitation, the density at the cis geometry in $S_1$ persists, because the light continuously replenishes it.
In contrast, SBR populates both the cis and trans regions from the earliest time shown.
The quantum yields reflect this difference, remaining close to zero in MASH and PSBR until $\sim70\,\fs$, whereas the SBR yield is nearly constant at $\sim0.6$ from the outset.
All three methods nevertheless deplete $S_0$ almost identically, so the total excited population alone does not reveal the failure of the secular approximation.

The origin of the SBR delocalization is more direct here than in the case of FC excitation.
In PSBR, the light excites a coherent superposition of eigenstates that is localized at the cis geometry, and these coherences are NICs.
In contrast, SBR excites the same eigenstates with the same rates but discards the coherences between them (Eq.~\eqref{eq:static_br_sources}), leaving a mixture of delocalized states.
The secular approximation therefore distorts the excitation itself, in addition to the subsequent relaxation.

The torsional Wigner distributions in Fig.~\ref{fig:wigner_rad_torsion} show how this distortion affects the nuclear motion.
These distributions include the ground-state contribution, which appears as the bright spot at the cis geometry.
We plot the full Wigner function rather than the light-induced change, so that negative regions reflect nonclassicality and not the depletion of the ground state.
In MASH and PSBR, a narrow diagonal ridge extends from this spot by $50\,\fs$ and reaches the CIs by $100\,\fs$, following the same outward motion as the FC wavepacket.
Continuous excitation populates the whole ridge at once, as density promoted at different times has traveled different distances.
By $200\,\fs$, both methods show density in the trans region, accompanied in PSBR by alternating fringes of positive and negative weight.
In SBR, the distribution is instead symmetric in $p_\phi$ and keeps nearly the same form at all times, changing mainly in magnitude.
The symmetry places as much density moving toward the cis geometry (positive $\phi$ and negative $p_\phi$) as away from it, even at $25\,\fs$, before any molecule could have left the cis region and returned.
This unphysical behavior is a direct consequence of the secular approximation, since a mixture of real vibronic eigenstates carries no net momentum at any geometry.
SBR therefore produces trans density without any directed motion from cis to trans.

The tuning-mode distributions at the second CI (SI Fig.~\ref{fig:wigner_rad_ci}) distinguish NICs from nonclassicality.
PSBR develops regions of negative weight once the density reaches the CI at $\sim100\,\fs$, resembling those that follow FC excitation.
SBR shows negative regions from the earliest time after the light is switched on, even though its state contains no coherence between vibronic eigenstates.
MASH reproduces the arrival time and overall shape of the PSBR distribution but develops no structured negative regions.
Nonclassical nuclear states therefore arise here without NICs or any other vibronic coherence, whereas MASH reproduces the effect of NICs on the coordinate-space dynamics without any nonclassical features.

\subsection{Density Matrix Comparison}
\label{sec:full_state_comparison}

While the densities and quantum yield described above provide a spatially resolved insight into density matrix dynamics, it is challenging to perform a global comparison of the similarity between a pair of density matrices.
We therefore use the superfidelity $G$ and the associated distance $C'$ of Miszczak \emph{et al.}~\cite{miszczak09superfidelity} to provide a global comparison of density matrices.
\begin{subequations}
\label{eq:main_superfidelity_metric}
\medmuskip=2mu \thickmuskip=3mu
\begin{align}
G(A,B)
&=\Tr(AB)+\sqrt{\bigl[1-\Tr(A^2)\bigr]
                        \bigl[1-\Tr(B^2)\bigr]},\\
C'(A,B)&=\sqrt{1-G(A,B)}.
\end{align}
\end{subequations}
For density matrices, $G$ is an upper bound on the quantum fidelity and $C'$ is a metric with $0\le C'\le1$. 

For MASH, applying the nuclear inverse Wigner transform to the trajectory estimator, projecting into the retained vibronic basis, and Hermitizing and trace-normalizing the result gives a quasi-density $\widetilde\rho_{\rm MASH}(t)$ that need not be positive semi-definite (see SI Sec.~\ref{sec:mash} for the electronic estimator and SI Sec.~\ref{sec:si_reconstruction} for the nuclear inverse Wigner transform and vibronic projection). The metric property holds on the entire ball $B_N$ of Hermitian, trace-one operators with $\Tr(X^2)\leq 1$, and a reconstructed MASH operator that lies outside $B_N$ is contracted radially towards the maximally mixed operator $\hat I_N/N$ (SI Sec.~\ref{sec:si_reconstruction}). For FC excitation, the comparison uses all 856 retained states, while for incoherent excitation, the optical-ground row and column are removed and the 855-state excited block is trace-normalized, so that the comparison concerns the prepared excited structure rather than the small absolute pump probability.

\begin{figure}[!tb]
\includegraphics[width=\columnwidth]{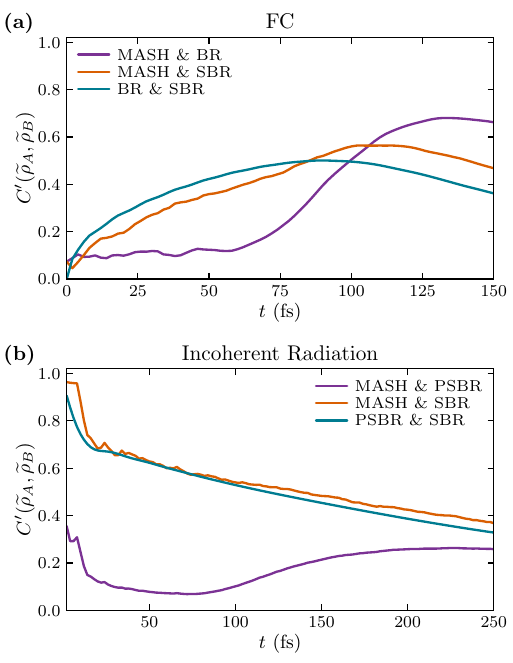}
\caption{Pairwise vibronic operator distances. \textbf{(a)} FC phonon dynamics for MASH, full nonsecular phonon BR, and SBR at all 76 stored times from $0$ to $150\,\fs$, over the 856 retained positive-parity states. \textbf{(b)} Incoherent excitation for MASH, PSBR, and SBR at all 125 nonzero stored times from $2$ to $250\,\fs$, after removing the optical ground state and normalizing the 855-state excited block. The MASH operator in panel~(b) is reconstructed from the optical gain branch. Each MASH calculation uses $10^7$ trajectories. Reconstruction combines the original population and coherence kernel of Eq.~\eqref{eq:mash_inverse_wigner_estimator} with the nuclear inverse Wigner transform. Every curve shows the metric $C'$ of Eq.~\eqref{eq:main_superfidelity_metric}. All operators are Hermitized and trace-normalized before comparison.}
\label{fig:operator_discrepancy}
\end{figure}

Fig.~\ref{fig:operator_discrepancy} shows the pairwise distances $C'$ of Eq.~\eqref{eq:main_superfidelity_metric} for MASH, BR, and SBR following FC excitation and for MASH, PSBR, and SBR under incoherent illumination.
Because BR and SBR start from the same FC state, their distance is zero at $t=0$. MASH and BR then become the closest pair during early wavepacket formation. As the packet spreads, the MASH--BR distance rises and BR and SBR become the closest pair. Under incoherent illumination, where the excited structures are constructed independently, MASH and PSBR are the closest pair throughout the sampled excitation window. Together with the coordinate maps and conditioned yields, the distance metric comparison supports early-time agreement between MASH and BR for FC relaxation and between MASH and PSBR for incoherent excitation.

\section{Conclusion}
\label{sec:conclusion}

We have developed a phase-space description of NICs and used it to investigate their origin in the 2S2M model under both impulsive FC excitation and continuous excitation by incoherent light.
Although the resulting dynamics differ, neither excitation itself creates coherence between electronic states.
In both cases, electronic coherence instead develops through the nonadiabatic coupling between electronic states and is transported by nuclear motion.
The phonon bath likewise does not directly generate electronic coherences, and instead acts locally on the nuclear motion.
At early times, the nonsecular master equations and MASH closely agree on the coordinate-space densities and quantum yields, whereas the secular approximation, which discards NICs and reduces relaxation to classical rate kinetics, delocalizes the densities.

Under the secular approximation, energy relaxation follows a classical rate law in which population moves incoherently between vibronic eigenstates.
Such a rate law describes classical motion only when the states it connects are themselves localized, e.g., the transitions between reactant and product wells in classical reaction rate theories.
The excited vibronic eigenstates of the 2S2M model are instead highly delocalized (Fig.~\ref{fig:vibronic_structure}), so classical kinetics between them does not correspond to classical motion of the nuclei and can rapidly transfer density to regions that the nuclear motion has not yet reached.
The secular approximation is not always a poor approximation to classical nuclear motion, and in systems whose vibronic eigenstates are localized it may well behave like a good classical approximation.
Rather, the sense in which the secular approximation is classical is largely independent of the sense in which classical trajectories or classical states are classical.
The correspondence between them depends on the properties of their respective bases.
Under incoherent excitation, the delocalized eigenstates also account for the nonclassical features of the secular dynamics.
The SBR state remains diagonal in the vibronic eigenbasis, so the negative regions in SI Fig.~\ref{fig:wigner_rad_ci} can only originate from the individual eigenstates.
NICs can serve as corrections to the delocalized classical rate laws of the secular equation, encoding localized states as coherent superpositions, thereby producing dynamics that more closely resemble classical nuclear trajectories.
However, the nonsecular dynamics still produce nonclassical molecular states with negative regions in their Wigner function, an important distinction from the semiclassical MASH dynamics.
The origin and interpretation of these negative regions are less clear than in the secular case.
We hypothesize that they arise from dynamical phenomena that MASH neglects: coherence between nuclear branches on different electronic states, which is not included in MASH's independent-trajectory approach \cite{mash23}, quantum corrections to the nuclear propagation on the anharmonic torsional potential, which are truncated in the QCLE \cite{kapral99mqc}, or both.
Future work propagating the QCLE directly, which includes the former but not the latter, would distinguish between them.

The two forms of excitation we considered expose the failure of the secular approximation in different ways.
After FC excitation, the secular approximation does not set the vibronic coherences created by the excitation to zero, but decouples them from the populations.
The SBR dynamics therefore populate an increasingly incoherent mixture of delocalized eigenstates, placing density in the trans well before the MASH and BR wavepackets have even spread across the cis region.
Under incoherent excitation, the secular approximation distorts the excitation itself, in addition to the subsequent relaxation.
SBR excites the same eigenstates with the same rates but discards the coherences between them, and therefore produces trans density without any directed motion from cis to trans.
It is noteworthy that the failures of the SBR dynamics can be understood as a timescale issue, where the equations of motion force the nuclei to move too quickly to match the environment-induced relaxation rates.
In the formal derivation of the Born-Markov-Secular approximation \cite{praBR21,davies74,alicki07}, the key step involves taking the limit that system-bath coupling goes to zero, dilating the time taken for transitions to occur until it is the slowest timescale in the system.
The failures of SBR dynamics can therefore be understood as a failure of this limit.
In a real system, the relaxation occurs on a finite timescale, in this case, faster than nuclear motions can implement, causing the failure of the secular approximation.

These results have three practical consequences.
First, the secular approximation is not, in general, a classical limit of the nuclear motion.
It imposes classical kinetics between eigenstates by distorting how the environment acts on the nuclei, and should be avoided when the coordinate-resolved dynamics of molecules with dense manifolds of delocalized vibronic eigenstates are of interest.
Second, the presence of NICs does not establish that a system behaves quantum mechanically, nor does their absence establish that it behaves classically.
Instead, the extent to which NICs reflect genuinely nonclassical behavior depends on the eigenbasis of the system under consideration.
A device intended to exploit nonclassical behavior must therefore be assessed for nonclassicality directly, e.g., in phase space, rather than through its coherences in the eigenbasis.
Third, MASH captures the effects of NICs on coordinate-space densities and quantum yields at early times without computing the vibronic eigenbasis, and can therefore extend these studies to larger molecular systems~\cite{cyclochallenge26}.
Coherence in the energy eigenbasis should thus not be equated with quantum behavior, nor its removal with a classical limit of molecular motion.

\section*{Data availability}

Code and data for all numerical calculations are openly available \cite{chowdhury26code,chowdhury26data}.

\section*{Acknowledgements}

The authors acknowledge computational resources provided by the Ohio Supercomputer Center under Project No. PAS3170. F. T. C. acknowledges discussions with Dr. Jonas Glatthard. A. D. acknowledges support from the U.S. Department of Energy, Office of Science, under Award No. DE-SC0026791.

\makeatletter
\let\auto@bib@innerbib\@empty
\makeatother

\clearpage
\onecolumngrid
\hoffset=21pt
\voffset=17pt
\textheight=649pt
\textwidth=465pt
\fontsize{10}{14}\selectfont
\newpage

\begingroup
\makeatletter
\def\@extra@b@citeb{supp}
\def\@extra@binfo{supp}
\immediate\write\@auxout{\string\def\string\@extra@binfo{supp}}
\let\auto@bib@innerbib\@empty
\patchcmd{\endthebibliography}{\label{LastBibItem}}{\label{LastBibItemSI}}{}{}%
\makeatother
\setcounter{section}{0}
\setcounter{subsection}{0}
\setcounter{equation}{0}
\setcounter{table}{0}
\setcounter{figure}{0}
\renewcommand{\thesection}{\arabic{section}}
\renewcommand{\thesubsection}{\thesection.\arabic{subsection}}
\renewcommand{\theequation}{S\arabic{equation}}
\renewcommand{\thetable}{S\arabic{table}}
\renewcommand{\thefigure}{S\arabic{figure}}
\renewcommand{\theHsection}{supp.\arabic{section}}
\renewcommand{\theHsubsection}{\theHsection.\arabic{subsection}}
\renewcommand{\theHequation}{supp.\arabic{equation}}
\renewcommand{\theHtable}{supp.\arabic{table}}
\renewcommand{\theHfigure}{supp.\arabic{figure}}

\begin{center}
  {\large\bfseries
    Supplementary Material\par
    \smallskip
    \resizebox{\linewidth}{!}{Nonclassicality and noise-induced coherences in coordinate-resolved vibronic motion}\par}
  \bigskip
  {\normalsize
    Farhan T.\ Chowdhury\,\orcidlink{0000-0001-8229-2374} and
    Amro Dodin\,\orcidlink{0000-0002-7258-7117}\par}
  {\small\itshape
    Department of Chemistry and Biochemistry,\\
    The Ohio State University, Columbus, Ohio 43210, United States\par}
\end{center}

\section{Phonon bath discretization}
\label{app:phonon_discretization}

The explicit MASH phonon baths represent the two Ohmic continua used in the BR calculation. Each continuum is discretized into $N_\alpha=80$ modes up to the cutoff $\Delta_{\max,\alpha}=10\,\omega_{c,\alpha}$. The modes carry equal increments of reorganization energy and are therefore most closely spaced at low frequencies. We use the discrete spectral-density convention, in units with $\hbar=1$,
\[
J_\alpha^{\rm disc}(\Delta)
=\frac{\pi}{2}\sum_{k=1}^{N_\alpha}
\frac{c_{\alpha k}^{2}}{\omega_{\alpha k}}\,
\delta(\Delta-\omega_{\alpha k}).
\]
In this convention, the reorganization energy below the cutoff is
\[
\lambda_\alpha^{\rm cap}
=\frac{1}{\pi}\int_0^{\Delta_{\max,\alpha}}
\frac{J_\alpha(\Delta)}{\Delta}\,\dd\Delta
=\frac{1}{2}\sum_{k=1}^{N_\alpha}
\frac{c_{\alpha k}^{2}}{\omega_{\alpha k}^{2}}.
\]
For the Ohmic spectral density of Eq.~\eqref{eq:phonon_spectral_density}, each of the $N_\alpha=80$ modes carries an increment
$\Delta\lambda_\alpha=\lambda_\alpha^{\rm cap}/N_\alpha$. The mode frequencies and couplings are therefore given by
\begin{subequations}
\label{eq:phonon_discretization}
\begin{equation}
\lambda_\alpha^{\rm cap}
=\frac{\eta_\alpha\omega_{c,\alpha}}{\pi}
\left(1-e^{-\Delta_{\max,\alpha}/\omega_{c,\alpha}}\right),
\end{equation}
\begin{equation}
\begin{aligned}
\omega_{\alpha k}
&=-\omega_{c,\alpha}\ln\!\left[
1-\frac{k}{N_\alpha}
\left(1-e^{-\Delta_{\max,\alpha}/\omega_{c,\alpha}}\right)
\right],\\
c_{\alpha k}
&=\omega_{\alpha k}\sqrt{2\Delta\lambda_\alpha},
\qquad k=1,\ldots,N_\alpha .
\end{aligned}
\end{equation}
\end{subequations}
With unit bath masses, the resulting discrete Hamiltonian is
\begin{equation}
H_{{\rm bath},\alpha}=\sum_k\left[\frac{P_{\alpha k}^2}{2}+\frac{\omega_{\alpha k}^2Q_{\alpha k}^2}{2}+\ket{S_1}\!\bra{S_1}\left(c_{\alpha k}a_\alpha Q_{\alpha k}+\frac{c_{\alpha k}^2a_\alpha^2}{2\omega_{\alpha k}^2}\right)\right],
\label{eq:phonon_discrete_hamiltonian_explicit}
\end{equation}
where $a_x=x$ and $a_\phi=1-\cos\phi$, with the counterterm preventing the bath from shifting the molecular potentials of Eq.~\eqref{eq:diabatic}. Initial bath coordinates and momenta are sampled from the thermal Wigner distribution of each mode at $298\,\mathrm{K}$. Fig.~\ref{fig:phonon_discretization_convergence} compares the cumulative continuum and discrete distributions for $N=5,10,20,40,80,200$ modes per bath. With $u=\omega/\omega_c$, the scaled spectrum is $j(u)=u e^{-u}$. The continuum cumulative integral $\Lambda(u)=\pi^{-1}\int_0^u j(v)/v\,\dd v$ is evaluated numerically on 500 equally spaced points from $10^{-12}$ to $10$. The corresponding discrete curve is $\widetilde{\Lambda}_N(u)=(N\pi)^{-1}\sum_{k=1}^{N} \mathbf{1}_{u_k\leq u}$, where $u_k=\omega_k/\omega_c$. For this diagnostic the staircase is normalized to $1/\pi$, while the capped continuum has total weight $(1-e^{-10})/\pi$. We evaluate the signed area between the two curves, $\epsilon_N=\int [\Lambda(u)-\widetilde{\Lambda}_N(u)]\,\dd u$, by the trapezoidal rule on the same grid. It decreases from $0.0558$ at 40 modes to $0.0256$ at 80 modes and $0.00868$ at 200 modes.
\begin{figure}[!ht]
\includegraphics[width=\textwidth]{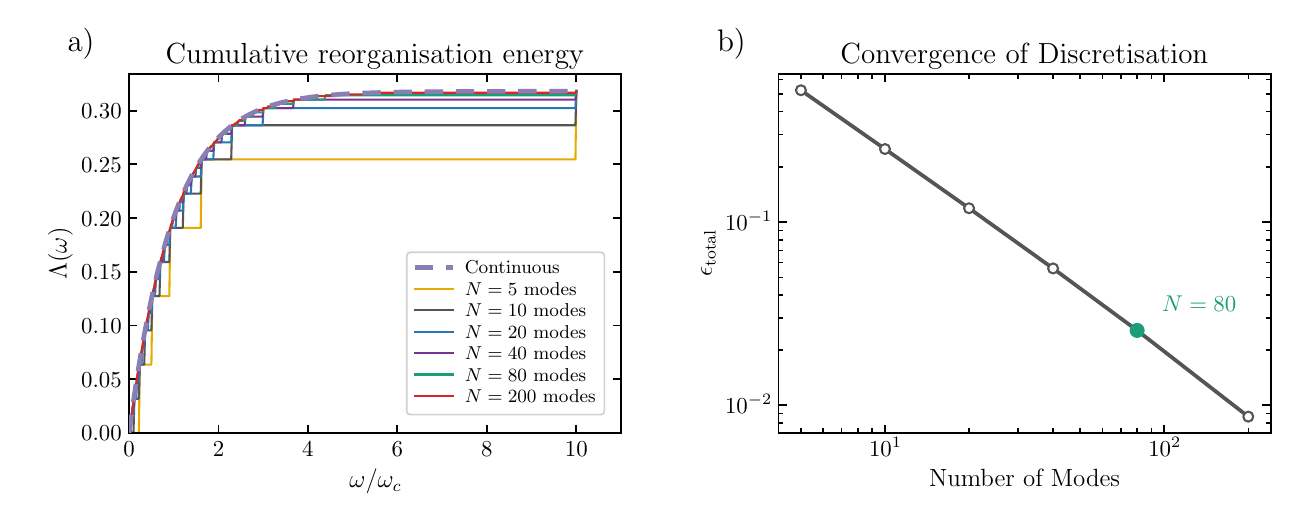}
\caption{Convergence of the density-weighted phonon bath discretization. \textbf{a)} Cumulative reorganization energy for the continuous Ohmic spectrum (purple dashed curve) and the discrete baths with $N=5,10,20,40,80,200$ modes. Each mode contributes $1/(N\pi)$ in the scaled units shown. \textbf{b)} Integrated difference $\epsilon_N$ between the continuum and discrete curves as a function of the number of modes, on logarithmic axes. The green curve in a) and the green point in b) indicate the 80 modes per bath used in the simulations.}
\label{fig:phonon_discretization_convergence}
\end{figure}

\section{Convergence with vibronic energy cutoff}
\label{app:cutoff}
A vibronic state has two components, $\psi_0(x,\phi)$ and $\psi_1(x,\phi)$, each defined over the continuous nuclear configuration space. A finite nuclear representation is required before it can be diagonalized or used to construct the BR generator. A discrete-variable representation (DVR) supplies this finite basis by sampling the nuclear coordinates on a grid. This discretization precedes any open-system approximation and introduces no additional bath or dynamical assumption. We obtain it with a direct-product DVR combining a 28-point sinc grid for $x\in[-7,7]$ \cite{colbert92sinc} and a 210-point periodic Fourier grid for $\phi$, so that each diabatic sheet contains $N_d=5880$ nuclear grid points. Its accuracy is controlled by the coordinate domains and grid resolution examined in this section and in Sec.~\ref{app:dvr_grid_convergence}. Reflection of the torsional coordinate divides the spectrum into two parity sectors. The BR initial states, Hamiltonian, phonon operators, and radiative dipole all preserve this symmetry. We therefore project the DVR Hamiltonian onto its exact positive- and negative-parity blocks, solve only the required low-energy portions of those two symmetric matrices, and merge the results in energy order. The resulting 2578-state all-parity structural basis is used in Fig.~\ref{fig:vibronic_structure}. The complete positive-parity subset at the nominal $3\,\eV$ boundary contains 856 states and ends at $3.00141\,\eV$ above the ground state. This subset supplies BR propagation and the common eigenbasis for operator comparisons. 

The BR dynamics retain the positive-parity block up to $3.00141\,\eV$ above the ground state (Sec.~\ref{sec:dvr}). This basis choice involves exact selection by parity, followed by a truncation at $3\,\eV$  energy, a cutoff previously shown to be sufficient for convergence of 2S2M photoisomerization dynamics \cite{chuang21yield}. To assess basis convergence, we consider the extended all-parity diagonalization providing the transition energy and Condon strength of every excited vibronic eigenstate,
\begin{equation}
\Delta_i=E_i-E_g,
\qquad
d_i=\mel{i}{\sx}{g},
\qquad
a_i=|d_i|^2.
\end{equation}
Here, $E_g$ is the vibronic ground-state energy, $\Delta_i$ is the energy of the transition $\ket g\rightarrow\ket i$, $d_i$ is its dimensionless Condon transition amplitude, and $a_i$ is the corresponding transition strength. In Fig.~\ref{fig:dvr_cutoff} and Eqs.~\eqref{eq:si_binned_dos}--\eqref{eq:si_weighted_condon}, $\omega_i=\Delta_i/(hc)$ denotes the spectroscopic wavenumber of transition $i$, expressed in $\mathrm{cm}^{-1}$. For display, the interval $[0,\omega_{\max}]$ is divided into 600 equal bins $B_k$ of width $\delta\omega$, which count either all excited reference states ($i\in\mathcal I_{\rm all}$) or only those with positive parity
($i\in\mathcal I_+$). Both are normalized by the same total count,
$N_{\rm all}=|\mathcal I_{\rm all}|$:
\begin{equation}
\rho_s(\omega_k)
=
\frac{1}{N_{\rm all}\delta\omega}
\sum_{i\in\mathcal I_s}
\mathbf 1_{B_k}(\omega_i),
\qquad
\label{eq:si_binned_dos}
s\in\{{\rm all},+\},
\end{equation}
where $\mathbf 1_{B_k}(\omega_i)$ is one when $\omega_i$ lies
in bin $B_k$ and zero otherwise. Summing the contributions
through bin $B_k$ gives the cumulative fractions,
\begin{equation}
P_{{\rm DOS},s}(\omega_k)=\sum_{\ell\leq k}\rho_s(\omega_\ell)\delta\omega.
\end{equation}
The dashed grey curve in Fig.~\ref{fig:dvr_cutoff} shows $P_{{\rm DOS},{\rm all}}$, labeled ``Cumulative DOS'', while the cyan curve shows $P_{{\rm DOS},+}$, labeled ``Positive-Parity Cumulative DOS''. The common normalization gives $P_{{\rm DOS},{\rm all}}(\omega_{\max})=1$ and $P_{{\rm DOS},+}(\omega_{\max})=N_+/N_{\rm all}$, where $N_+=|\mathcal I_+|$ is the number of positive-parity states. The shaded difference, $P_{{\rm DOS},{\rm all}}-P_{{\rm DOS},+}$ shows the cumulative negative-parity DOS excluded by symmetry selection.

\begin{figure}[b]
\centerline{\includegraphics[width=0.96\textwidth]{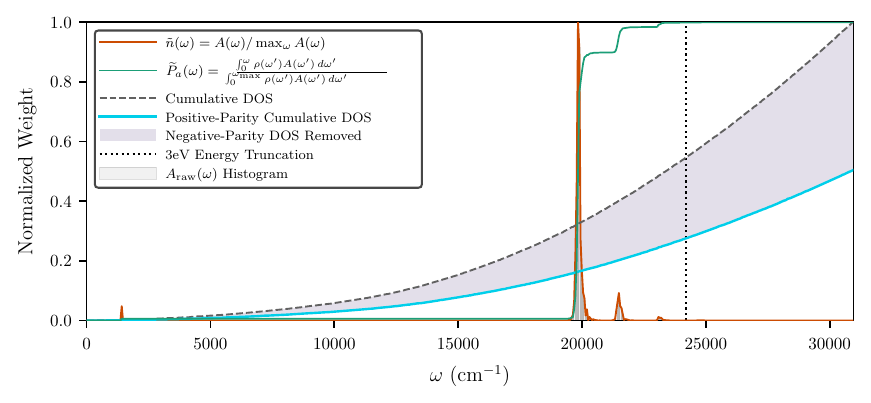}}
\caption{DVR spectral and energy-truncation validation with explicit parity resolution.  Dashed grey is the cumulative DOS before parity selection, cyan is the positive-parity cumulative DOS, and the shaded difference is the negative-parity DOS removed, with both curves using the same normalization over the full all-parity excited-state count. The dotted line indicates the $3\,\eV$ energy truncation applied. The grey histogram shows the positive-parity binned Condon-strength density $A_{\rm raw}(\omega)$, displayed on the common peak-normalized scale, orange is $\widetilde n(\omega)=A(\omega)/\max_{\omega'}A(\omega')$, and green is the normalized cumulative DOS-weighted Condon diagnostic
$\widetilde P_a(\omega)$ defined in the text and quoted in the legend. The dotted line marks the nominal $3\,\eV$ truncation.  Because $\sx$
preserves torsional parity, the negative-parity sector is dark from the
positive-parity ground state.  
The reference spectrum shown here extends to $3.84\,\eV$ above the ground state and is computed on a finer grid ($48\times240$) than that used in Fig.~\ref{fig:vibronic_structure} ($28\times210$).
On the $28\times210$ grid, the propagated block contains 856 positive-parity states through $3.00141\,\eV$, while a direct unbinned sum shows that the nominal $3\,\eV$ truncation retains $99.877\%$ of the positive-parity Condon strength.}
\label{fig:dvr_cutoff}
\end{figure}

The optical diagnostics are evaluated only within the positive-parity sector. The unnormalized binned Condon-strength density appearing as
$A_{\rm raw}(\omega)$ in the legend is
\begin{equation}
A_{\rm raw}(\omega_k)=\frac{1}{\delta\omega}\sum_{i\in\mathcal I_+}a_i\,\mathbf 1_{B_k}(\omega_i).
\end{equation}
The grey histogram displays this binned profile after peak normalization so that it can share the common vertical axis.  Writing $A(\omega)\equiv A_{\rm raw}(\omega)$, the orange curve is the normalization quoted in the legend,
\begin{equation}
\widetilde n(\omega)=\frac{A(\omega)}{\max_{\omega'}A(\omega')}.
\end{equation}
Thus, $\widetilde n(\omega)$ reports where the positive-parity Condon strength is concentrated spectrally. The green curve is the cumulative DOS-weighted Condon diagnostic quoted in the legend,
\begin{equation}
\widetilde P_a(\omega)=\frac{\int_0^\omega
\rho(\omega')A(\omega')\,\mathrm{d}\omega'}{\int_0^{\omega_{\max}}\rho(\omega')A(\omega')\,\mathrm{d}\omega'},
\qquad\rho(\omega)\equiv\rho_+(\omega).
\label{eq:si_weighted_condon}
\end{equation}
The factor $\rho(\omega)$ is the positive-parity state density, while $A(\omega)$ is the corresponding binned Condon-strength density. Accordingly, $\widetilde P_a$ accumulates spectral regions in which both the state density and Condon strength are appreciable. Its denominator fixes $\widetilde P_a(\omega_{\max})=1$. This binned diagnostic is distinct from the direct unbinned fraction of retained Condon strength,
\begin{equation}
\eta_a(E_{\rm c})
=
\sum_{\substack{i\in\mathcal I_+\\ \Delta_i\leq E_{\rm c}}} a_i
\;\bigg/\;
\sum_{i\in\mathcal I_+} a_i,
\end{equation}
which is used to quantify the optical completeness of the energy truncation. The vibronic ground state has positive torsional parity, and $\sx$ preserves that parity. The negative-parity sector is therefore dark to numerical precision, despite containing $49.6\%$ of the reference excited states. The dotted line marks the nominal $3\,\eV$ boundary.  Of the positive-parity states, 855 states, including the ground state, lie at or below exactly $3\,\eV$. The fixed 856-state selection ends at $3.00141\,\eV$, $1.41\,\mathrm{meV}$ above the nominal cutoff, whereas the next state, at $3.00448\,\eV$, is excluded. The direct unbinned sum gives $\eta_a(3\,\eV)=0.99877$, so the nominal truncation captures $99.877\%$ of the positive-parity Condon strength in the extended reference. The parity selection therefore removes an optically dark symmetry sector, while the energy truncation retains essentially all transition strength relevant to the radiation calculations in the main text.  State counts quoted for the dynamical block include $\ket g$, whereas the DOS and optical sums above run over excited states.

\section{Convergence with DVR grid size}
\label{app:dvr_grid_convergence}

The truncation test in Sec.~\ref{app:cutoff} assumes that the
$28\times210$ grid resolves the spectrum throughout the retained energy window.  We test this directly for the isolated-system Hamiltonian, before introducing an open-system approximation or propagating the density operator. Every calculation uses the parameters in Table~\ref{tab:system_parameters}, the domains $x\in[-7,7]$ and $\phi\in[-\pi/2,3\pi/2)$, and the sinc- and Fourier-DVR kinetic-energy matrices, with the potentials reevaluated at each grid point. A grid $G=(N_x,N_\phi)$ gives a DVR Hamiltonian of dimension $d_G=2N_xN_\phi$; for the selected $28\times210$ grid, $d_G=11760$.  This coordinate-resolved convergence test is motivated by findings which showed that an under-resolved torsional basis in a related three-mode PSB3 model qualitatively suppressed ground-state cis--trans oscillations, which reappeared once the basis was sufficiently converged \cite{aarabi25}. The two coordinates are tested separately within the positive-parity sector used for the dynamics.  In the $x$ sweep, $N_\phi=240$ and $N_x\in\{12,16,20,24,28,32,36\}$ against the reference $N_x^{\rm ref}=75$. In the torsional sweep, $N_x=48$ and $N_\phi\in\{60,90,\ldots,360\}$ in steps of 30 against $N_\phi^{\rm ref}=380$.  The references are deliberately finer than every plotted grid and are used only to define the convergence error.  For every grid, the lowest 2000 positive-parity eigenvalues are calculated and shifted by their own ground-state energy, $\varepsilon_k^{(G)}=E_k^{(G)}-E_1^{(G)}$, which removes a common offset and compares the physically relevant internal level structure.

\begin{figure}[!ht]
\includegraphics[width=\textwidth]{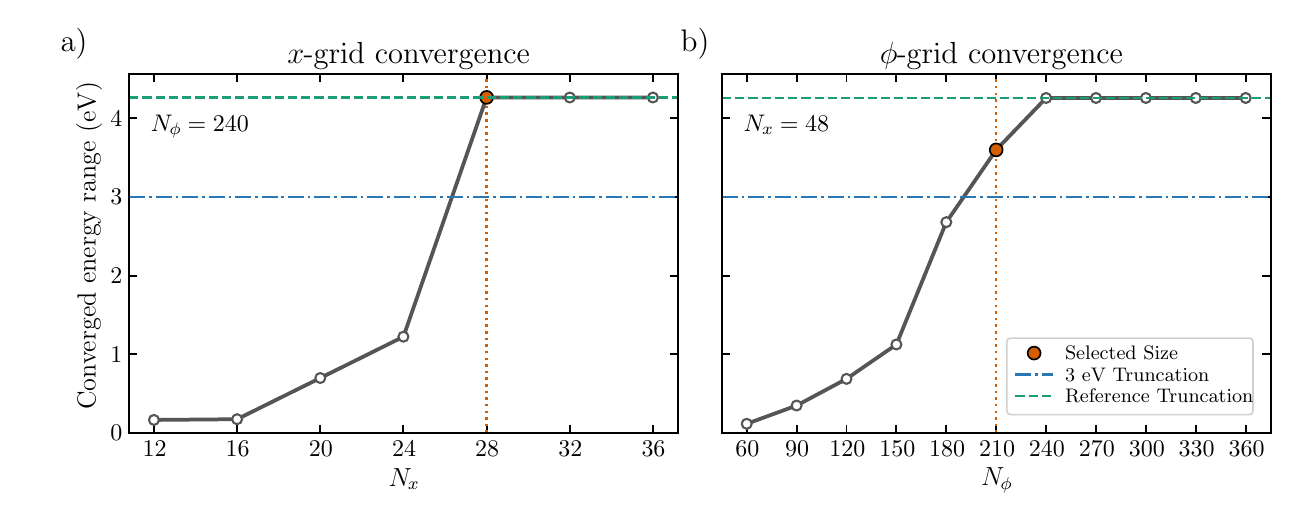}
\caption{Positive-parity DVR basis convergence for 2000 states. Panel a) varies $N_x$ while keeping $N_\phi=240$ while panel b) varies $N_\phi$ while keeping $N_x=48$.  Panel a) shows the uniformly spaced $N_x=12$--36 sequence. Each grey marker is the continuously converged energy $E_{\rm conv}$ from Eq.~\eqref{eq:dvr_converged_energy} (the positive-parity cumulative state count agrees with the corresponding finer reference grid to within one percent at that energy and at every lower energy).  The orange dotted line and filled circle identify the selected grid size. The blue dash--dot line marks the $3\,\eV$ dynamical truncation, which retains 856 positive-parity states, while the green dashed line marks the 2000-state reference truncation of the appropriate spectrum. A grey point at or above a horizontal line means that the complete positive-parity spectrum through that energy satisfies our convergence criterion. }
\label{fig:dvr_basis_convergence}
\end{figure}

For each candidate grid $G$, we use a uniform mesh $\mathcal E_G$ of 50,001 energies from zero to $\min\!\bigl(\varepsilon_{2000}^{(G)},\varepsilon_{2000}^{(G_{\rm ref})}\bigr)$. With $\Theta$ denoting the Heaviside function and $\Theta(0)=1$, the integrated density of states and its running-maximum fractional error against the reference grid are
\begin{equation}
\begin{aligned}
\mathcal N_G(E)&=\sum_{k=1}^{2000}
\Theta\!\left(E-\varepsilon_k^{(G)}\right),\\
D_G(E)&=\max_{\substack{E'\in\mathcal E_G\\ E'\le E}}
\frac{\left|\mathcal N_G(E')-\mathcal N_{G_{\rm ref}}(E')\right|}
{\max\!\left[\mathcal N_{G_{\rm ref}}(E'),1\right]}.
\end{aligned}
\label{eq:dvr_integrated_dos}
\end{equation}
The maximum with one prevents division by zero at the bottom of the spectrum. The running maximum ensures that an isolated small error at high energy cannot hide a larger error at lower energy. The upper limit of the continuously converged energy range is
\begin{equation}
E_{\rm conv}(G)= \max\left\{E\in\mathcal E_G : D_G(E)\le 0.01\right\}.
\label{eq:dvr_converged_energy}
\end{equation}
Every sampled energy up to and including $E_{\rm conv}(G)$ therefore satisfies the one-percent tolerance. The value $E_{\rm conv}(G)$ is the ordinate of each grey marker in Fig.~\ref{fig:dvr_basis_convergence}.

For the $x$ sweep, $N_x=28$ is continuously converged through $4.265\,\eV$, reaching the 2000-state reference line, while in the torsional sweep, $N_\phi=210$ is continuously converged through $3.598\,\eV$.  This clears the $3.00141\,\eV$ upper edge of the 856-state dynamical block, so the selected $28\times210$ DVR resolves the cumulative state count throughout the retained energy window. Hence the basis-selection is robust to the one-percent convergence margin above that window, motivating the choice to retain the $28\times210$ grid.

\section{Mapping Approach to Surface Hopping}
\label{sec:mash}

In FC relaxation, the spin evolves without resampling, while under incoherent excitation we draw a new spin~\cite{mash23} only at the optical source insertion, shared by the gain and loss terms, at the nuclear coordinates and momenta reached by the trajectory (SI Sec.~\ref{sec:white_noise}). The full coordinate vector is $X=(x,\phi,\{Q_{xk}\},\{Q_{\phi k}\})$, and at each $X$ the two-state potential formed from Eqs.~\eqref{eq:diabatic} and \eqref{eq:discrete_phonon_hamiltonian} is diagonalized to give bath-dressed local states $\ket{a(X)}$, energies $\mathcal V_a(X)$, and a real eigenvector matrix $U_{na}(X)=\braket{S_n}{a(X)}$. In the absence of the explicit bath coordinates, these reduce to the states and energies $\ket{\pm(x,\phi)}$ and
$V_\pm(x,\phi)$ of Eq.~\eqref{eq:adiabatic_surfaces}. The adiabatic basis has order $(+,-)$, so $S_z>0$ selects the upper surface. Auxiliary spins are sampled uniformly on the unit sphere with probability measure $\dd\Omega/(4\pi)$. With the initial electronic operator in this basis given as $\rho_{\mathrm{el},0}^{\mathrm{ad}}=(\tau\hat I_2+\bm a\cdot\hat{\bm\sigma})/2$, where $\tau$ is its trace and $\bm a$ its Bloch vector, the correlation weights are $\mathcal W_{\rm PP}=2|S_z|$, $\mathcal W_{\rm PC}=\mathcal W_{\rm CP}=2$, and $\mathcal W_{\rm CC}=3$, with P and C denoting adiabatic populations and coherences \cite{mash23,mannouch24coherence}. Uniform sphere sampling incorporates the correlation weights into two trajectory weights
\begin{equation}
\begin{aligned}
u_0&=a_xS_x(0)+a_yS_y(0),\\
v_0&=\tau+a_z\operatorname{sgn}S_z(0),\\
w_{\rm P}&=2\bigl[|S_z(0)|v_0+u_0\bigr],\\
w_{\rm C}&=2v_0+3u_0.
\end{aligned}
\label{eq:mannouch_correlation_weights}
\end{equation}
The factor two converts the original measure $\dd\Omega/(2\pi)$ to the uniform probability measure. Between source insertions, the weights remain fixed. The adiabatic population estimators are $w_{\rm P}\Theta(\pm S_z(t))$, and the transverse Bloch estimators are $w_{\rm C}S_x(t)$ and $w_{\rm C}S_y(t)$. These weights define the original MASH electronic kernel in the adiabatic basis. Rotating it with $U(X_t)$ gives the fixed-diabatic kernel:
\begin{equation}
\begin{aligned}
K_{\rm M}^{\rm ad}(t)=\frac12\Bigl[&w_{\rm P}\hat I_2
+w_{\rm P}\operatorname{sgn}S_z(t)\hat\sigma_z+w_{\rm C}\bigl(S_x(t)\hat\sigma_x+S_y(t)\hat\sigma_y\bigr)\Bigr],\\
R_{\rm M}(t)&=U(X_t)K_{\rm M}^{\rm ad}(t)U^\dagger(X_t).
\end{aligned}
\label{eq:mash_inverse_wigner_estimator}
\end{equation}
An individual kernel has trace $w_{\rm P}$ and need not be positive. This signed estimator depends on both the current spin and the initial operator through its weights, and as such is not a pure-state projector. At preparation, averaging over uniformly sampled auxiliary spins gives $\langle w_{\rm P}\rangle=\tau$, $\langle w_{\rm P}\operatorname{sgn}S_z\rangle=a_z$, and $\langle w_{\rm C}S_{x,y}\rangle=a_{x,y}$, recovering the input operator. The same kernel supplies the coordinate observables and the reconstructed quasi-density in Fig.~\ref{fig:operator_discrepancy}. At a detected crossing of $S_z=0$, the rescaling direction is the nonadiabatic coupling of the two bath-dressed surfaces. For masses $m_j$, define its unit mass-weighted direction and the corresponding momentum component by
\begin{equation}
\begin{aligned}
d_j&=\mel{+(X)}{\partial_{X_j}}{-(X)},\\
\widehat d_j&=\frac{d_j/\sqrt{m_j}}{\sqrt{\sum_k d_k^2/m_k}},
&p_\parallel&=\sum_j\frac{p_j}{\sqrt{m_j}}\widehat d_j.
\end{aligned}
\label{eq:mannouch_rescaling_direction}
\end{equation}
The analytic derivative couplings include the explicit bath coordinates. Within a symmetric Cayley-split step, safeguarded secant and bisection refinement locates the equator crossing. Our solver checks the crossing direction before applying the momentum impulse. For $\Delta E=\mathcal V_b-\mathcal V_a$, an allowed hop replaces $p_\parallel$ by $\operatorname{sgn}(p_\parallel)\sqrt{p_\parallel^2-2\Delta E}$, leaving perpendicular mass-weighted momenta unchanged. If $p_\parallel^2<2\Delta E$, the frustrated hop retains surface $a$ and reverses only $p_\parallel$. The solver then propagates the remaining interval, subdividing locally if an event remains unresolved. The spin variables therefore determine the active surface without an additional stochastic hopping rule or an ad hoc decoherence correction. The FC calculation samples the Wigner distribution of the harmonic ground packet at the cis minimum and places it vertically on $S_1$. Since $m_x^{-1}=\omega_x$, the uncoupled tuning-mode Hamiltonian is $\omega_x(\hat p_x^2+x^2)/2$, so $x$ and $p_x$ are dimensionless oscillator variables \cite{hahn00retinal,chuang22wavepacket}. The widths are
\begin{equation}
\sigma_x^2=\sigma_{p_x}^2=\frac12,
\quad
\omega_\phi=\sqrt{\frac{W_0}{2m_\phi}},
\quad
\sigma_\phi^2=\frac{1}{2m_\phi\omega_\phi},
\quad
\sigma_{p_\phi}^2=\frac{m_\phi\omega_\phi}{2}.
\label{eq:fc_widths}
\end{equation}
The BR launch is given in Eq.~\eqref{eq:br_fc_launch} \cite{hahn00retinal,balzer05retinal}. MASH samples the Wigner representation of the same harmonic nuclear preparation. The electronic input to Eq.~\eqref{eq:mannouch_correlation_weights} is the pure-state projector $U^\dagger\ket{S_1}\!\bra{S_1}U$, with $\tau=1$. Uniform sampling of the auxiliary spin $\bm S(0)$ evaluates the sphere integral. Averaging the preparation-weighted estimators recovers the pure-$S_1$ projector.

For incoherent excitation, we sample the zero-temperature harmonic Wigner distribution about the cis minimum of the bare molecular surface $V_-$. The torsional widths are those of Eq.~\eqref{eq:fc_widths}. The tuning-mode curvature is $\omega_x-2\lambda^2/(E_1-E_0)$, giving
\[
\Omega_x=\sqrt{\frac{\omega_x-2\lambda^2/(E_1-E_0)}{m_x}},\qquad
\sigma_x^2=\frac{1}{2m_x\Omega_x},\qquad
\sigma_{p_x}^2=\frac{m_x\Omega_x}{2}.
\]
We draw the phonon coordinates and momenta independently from their thermal Wigner distributions. This harmonic nuclear preparation approximates the vibronic ground state $\ket g$ used by PSBR and SBR.

For all MASH calculations under incoherent excitation, we set the initial adiabatic population difference to $\Delta P=P_{-}-P_{+}=1$~\cite{mannouch24coherence}. We define the adiabatic states at each sampled $X$ by diagonalizing the two-state potential including both phonon baths. The electronic projector is therefore $\ket{-(X)}\!\bra{-(X)}$, with $\tau=1$ and $\bm a=(0,0,-1)$ in that basis. The auxiliary spin is sampled uniformly over the full sphere. Equation~\eqref{eq:mannouch_correlation_weights} then gives
\[
w_{\rm P}=4|S_z(0)|\Theta[-S_z(0)],\qquad
w_{\rm C}=4\Theta[-S_z(0)].
\]
Both weights vanish for upper-hemisphere draws. This choice concerns only the initial electronic state. The optical source is evaluated at the later insertion geometry as described in Sec.~\ref{sec:white_noise}.

\section{Bloch--Redfield implementation}
\label{sec:redfield}

The phonon Redfield tensor of Eq.~\eqref{eq:redfield_tensor} is built from the eigenbasis matrix elements $A^\alpha_{ij}=\mel{i}{\hat A_\alpha}{j}$, the signed transition energies $\Delta_{ij}=E_i-E_j$, the corresponding Bohr frequencies $\omega_{ij}=\Delta_{ij}/\hbar$, and the Bose function $n_{\rm B}(\Delta)=(e^{\beta\Delta}-1)^{-1}$, with $\beta=(k_{\rm B}T)^{-1}$.
We store the auxiliary bath weight,
\begin{equation}
B_\alpha^{(+)}(\Delta)=
\begin{cases}
\pi J_\alpha(\Delta)\,n_{\rm B}(\Delta),&\Delta>0,\\
\pi J_\alpha(|\Delta|)\,[n_{\rm B}(|\Delta|)+1],&\Delta<0,\\
\pi\eta_\alpha/\beta,&\Delta=0,
\end{cases}
\label{eq:bplus}
\end{equation}
where $\Delta>0$ describes absorption from the bath and $\Delta<0$ describes emission into it.
The auxiliary weight equals $\pi$ times the real one-sided correlation transform, $\Gamma_\alpha(\Delta)=B_\alpha^{(+)}(\Delta)/\pi$ in the notation of Eq.~\eqref{eq:redfield_tensor}.
To relate it to the oscillator bath, we write $u=\tau/\hbar$ for the variable conjugate to energy and define $C_\alpha^{(u)}(u)\equiv C_\alpha(\hbar u)$, where $\tau$ is the physical time in Eq.~\eqref{eq:bath_correlation_function}. The bath correlation and its transform satisfy
\begin{equation}
\begin{aligned}
C_\alpha^{(u)}(u)=\frac{1}{\pi}\int_0^\infty\dd\Delta'\,
J_\alpha(\Delta')\Bigl[&[n_{\rm B}(\Delta')+1]e^{-i\Delta' u}+n_{\rm B}(\Delta')e^{i\Delta' u}\Bigr],\\
\operatorname{Re}\int_0^\infty\dd u\,e^{-i\Delta u}C_\alpha^{(u)}(u)
&=\frac{B_\alpha^{(+)}(\Delta)}{\pi}.
\end{aligned}
\label{eq:phonon_correlation_normalization}
\end{equation}
Their $n_{\rm B}$ and $n_{\rm B}+1$ factors impose detailed balance and drive thermal relaxation, and the zero-gap real coefficient is $\eta_\alpha/\beta$. The BR calculations therefore share the discretized MASH bath's oscillator-correlation normalization, without rescaling $\eta_\alpha$ or time between methods. Removing the optical-ground row and column from the phonon coupling operators in the radiation calculation leaves this normalization unchanged.

We avoid constructing the full four-index Redfield tensor by using the algebraically equivalent Pollard--Friesner factorization \cite{pollard94}:
\begin{equation}
\begin{aligned}
(P^{+,\alpha})_{ij}
&=A^\alpha_{ij}\,\frac{B_\alpha^{(+)}(\Delta_{ij})}{\pi},\\
(P^{-,\alpha})_{ij}
&=A^\alpha_{ij}\,\frac{B_\alpha^{(+)}(\Delta_{ji})}{\pi},\\
M^+&=\sum_\alpha A^\alpha P^{+,\alpha},
&M^-&=\sum_\alpha P^{-,\alpha}A^\alpha.
\end{aligned}
\label{eq:factorized_br_objects}
\end{equation}
With the convention in Eq.~\eqref{eq:bplus}, the $P^{\pm,\alpha}$ and $M^\pm$ matrices have units of energy.
The phonon Bloch--Redfield generator is therefore
\begin{equation}
\begin{aligned}
\mathcal L_{\rm ph}^{\rm BR}[\rho]
={}&\frac{1}{\hbar}\Biggl[-M^+\rho-\rho M^-+\sum_{\alpha=x,\phi}\left(
P^{+,\alpha}\rho A^\alpha
+A^\alpha\rho P^{-,\alpha}
\right)\Biggr].
\end{aligned}
\label{eq:factorized_br_rhs}
\end{equation}
This form retains population--coherence and coherence--coherence coupling while reducing the four-index Redfield contraction to ordinary matrix multiplications. The associated unitary contribution to $\dot\rho_{ij}$ is $-i\omega_{ij}\rho_{ij}$, and the conversion between this physical-time expression and the dimensionless propagation units is given in Sec.~\ref{sec:si_propagation}. The box below shows how Eq.~\eqref{eq:factorized_br_rhs} decomposes into matrix operations.

\begin{softwarebox}[breakable]{Pollard--Friesner factorization}
For each bath channel, the matrices in Eq.~\eqref{eq:factorized_br_objects} are built once by

\begin{lstlisting}[style=juliabox]
Pplus = [Matrix{Float64}(Aops[a] .* (Bplus[a] ./ pi)) for a in eachindex(Aops)]
Pminus = [Matrix{Float64}(Aops[a] .* transpose(Bplus[a] ./ pi)) for a in eachindex(Aops)]
Lambda_plus = [Matrix{Float64}(Aops[a] * Pplus[a]) for a in eachindex(Aops)]
Lambda_minus = [Matrix{Float64}(Pminus[a] * Aops[a]) for a in eachindex(Aops)]
\end{lstlisting}

The stored \texttt{Bplus} is $B_\alpha^{(+)}$ of Eq.~\eqref{eq:bplus}.

The channel products are then summed to obtain \texttt{M\_plus} and
\texttt{M\_minus}.  At each right-hand-side evaluation,
Eq.~\eqref{eq:factorized_br_rhs} is applied directly as

\begin{lstlisting}[style=juliabox]
mul!(drho, ops.M_plus, rho, -1.0, 0.0)
mul!(drho, rho, ops.M_minus, -1.0, 1.0)
@. drho += -1im * ops.omega * rho

@inbounds for a in eachindex(ops.Aops)
    A = ops.Aops[a]
    Pp = ops.Pplus[a]
    Pm = ops.Pminus[a]

    mul!(workspace.tmp1, rho, A)
    mul!(drho, Pp, workspace.tmp1, 1.0, 1.0)

    mul!(workspace.tmp1, rho, Pm)
    mul!(drho, A, workspace.tmp1, 1.0, 1.0)
end
\end{lstlisting}

The first two \texttt{mul!} calls apply the two loss terms, the elementwise line adds the Hamiltonian phase, and the loop adds the two bath-resolved gain terms.  The array \texttt{workspace.tmp1} is reusable scratch space.  Thus neither a rank-four Redfield tensor nor a fitted transition-rate table enters this path. Julia's \texttt{@inbounds} annotation suppresses repeated array-bounds checks inside this performance-critical loop.  It is safe here because
\texttt{Aops}, \texttt{Pplus}, and \texttt{Pminus} are constructed with the same channel indexing (it is an implementation optimization and does not alter the calculation). The excerpts are taken directly from \texttt{quantum/src/kernels/PollardFriesner.jl}, with the rearrangement following Ref.~\cite{pollard94}.
\end{softwarebox}

In SBR, the phonon contribution is
$(\dot p_i)_{\rm ph}=\sum_k W^{\rm ph}_{i\leftarrow k}p_k$,
with directional rates
\begin{equation}
\begin{aligned}
W^{\rm ph}_{i\leftarrow k}
&=2\sum_{\alpha=x,\phi}
\left|A^\alpha_{ik}\right|^2
\frac{B_\alpha^{(+)}(\Delta_{ik})}{\pi\hbar},
\qquad i\ne k,\\
W^{\rm ph}_{k\leftarrow k}
&=-\sum_{i\ne k}W^{\rm ph}_{i\leftarrow k}.
\end{aligned}
\label{eq:sbr_directional_rate}
\end{equation}
The two conjugate gain contributions in Eq.~\eqref{eq:factorized_br_rhs} produce the factor of two. Every column of $W^{\rm ph}$ sums to zero, so the total population is conserved. For $E_i>E_k$, the upward and downward rates obey detailed balance at the bath temperature, $W^{\rm ph}_{i\leftarrow k}/W^{\rm ph}_{k\leftarrow i}=e^{-\beta\Delta_{ik}}$. Under incoherent radiation, the optical rates $r_i$ for $g\to i$ and $r_i+\gamma_i$ for $i\to g$
are also included for each $i\in\mathcal B_{\rm e}$. For the FC calculation, SBR and BR receive the same full matrix $\rho_{\rm FC}$ from Eq.~\eqref{eq:br_fc_launch}, including every off-diagonal element.
Secularization does not alter this prepared state. Instead, each FC coherence evolves independently in SBR as $\rho_{ij}(t)=\rho_{ij}(0)e^{\chi_{ij}t}$ for $i\ne j$, with
\begin{equation}
\begin{aligned}
\chi_{ij}={}&-i\omega_{ij}+\frac{1}{\hbar}\sum_{\alpha=x,\phi}\Bigl[
\left(P^{+,\alpha}\right)_{ii}A^\alpha_{jj}
+A^\alpha_{ii}\left(P^{-,\alpha}\right)_{jj}-\left(A^\alpha P^{+,\alpha}\right)_{ii}
-\left(P^{-,\alpha}A^\alpha\right)_{jj}\Bigr].
\end{aligned}
\label{eq:sbr_coherence_coefficient}
\end{equation}
SBR populations receive no feedback from the coherences already present in $\rho_{\rm FC}$, while BR retains that feedback when propagating the complete density matrix. The FC comparison thus tests how the two phonon generators evolve the same prepared state.

The sign of an eigenvector is arbitrary, whereas the collective source must be invariant to that numerical choice. We therefore define a positive-dipole gauge, $d_i\ge0$, when writing Eqs.~\eqref{eq:static_br_sources} and~\eqref{eq:psbr_radiation_generator}.

\section{Semiclassical Radiation Generator}
\label{sec:white_noise}

MASH propagation does not use the global vibronic eigenbasis on which BR applies Eq.~\eqref{eq:psbr_radiation_generator}, so we build its radiation source locally. At the molecular geometry $R=(x,\phi)$, the bare Hamiltonian of Eq.~\eqref{eq:system_hamiltonian} gives the gap $\Delta E(R)=V_+(R)-V_-(R)$ and the transition amplitude $d_{+-}(R)=\mel{+(R)}{\sx}{-(R)}$. In the reflection approximation, the local stimulated rate is
\begin{equation}
k_{\rm rad}(R)=\bar n\,|d_{+-}(R)|^2
\Gamma_A\!\left(\Delta E(R),|\bm\mu|\right),
\label{eq:local_einstein_rate}
\end{equation}
where $\Gamma_A$ is the Einstein spontaneous-emission rate for a 10~D dipole. With $\hat A_{+-}=\ket{+(R)}\!\bra{-(R)}+\ket{-(R)}\!\bra{+(R)}$ and a real Wiener increment $\dd W$ of zero mean and variance $\dd t$, the radiation propagator at fixed $R$ is
\begin{equation}
\hat U_{\rm rad}(R)=
\exp\!\left[-i\sqrt{k_{\rm rad}(R)}\,\hat A_{+-}\,\dd W\right].
\label{eq:white_noise_field}
\end{equation}
Since $\hat A_{+-}^2=\hat I_{\rm el}$, averaging gives
\begin{equation}
\Eavg\!\left[\hat U_{\rm rad}\rhat\hat U_{\rm rad}^{\dagger}\right]-\rhat
=k_{\rm rad}(R)\left(\hat A_{+-}\rhat\hat A_{+-}-\rhat\right)\dd t
+\mathcal O(\dd t^2).
\label{eq:white_noise_generator}
\end{equation}
The Hermitian operator $\hat A_{+-}$ gives equal local absorption and stimulated-emission coefficients~\cite{dodin21review}. We evaluate the first-order response by sampling one source bin uniformly from the propagation window $[0,T]$ and inserting the source at its midpoint $s$. With $R_-$ denoting the electronic kernel immediately before insertion, the gain and loss inputs are $\hat A_{+-}R_-\hat A_{+-}$ and $R_-$, respectively. We rotate both into the bath-dressed basis and evaluate their weights from Eq.~\eqref{eq:mannouch_correlation_weights} using one new auxiliary spin, drawn uniformly over the unit Bloch sphere~\cite{mash23}. This spin selects the active surface through Eq.~\eqref{eq:mash_active_surface}. The two contributions follow the same subsequent trajectory with different population and coherence weights. With $\xi$ denoting the sampled initial conditions and insertion spin, the response is
\begin{equation}
\delta\rhat_{\rm rad}^{(1)}(t)
=T\,\Eavg_{s,\xi}\!\left[
\mathbf 1_{s<t}\,k_{\rm rad}\bigl(R_s(\xi)\bigr)
\bigl(\rhat_+(t;s,\xi)-\rhat_-(t;s,\xi)\bigr)
\right],
\label{eq:paired_source}
\end{equation}
where $R_s(\xi)$ is the insertion geometry. Insertion leaves the nuclear coordinates and momenta unchanged, and only the gain branch enters the conditioned yield.

\section{Propagation}
\label{sec:si_propagation}

All dynamical calculations use a physical time step of $h=1\,\fs$.  The FC BR and radiative PSBR density matrices are propagated with a fourth-order Lawson scheme that treats the diagonal Hamiltonian commutator analytically. We split the complete equation as
\begin{equation}
\dot\rho=\mathcal L_0[\rho]+\mathcal R(t,\rho),
\qquad
\bigl(\mathcal L_0[\rho]\bigr)_{ij}=-i\omega_{ij}\rho_{ij},
\label{eq:sup_lawson_split}
\end{equation}
where $\mathcal R$ contains the complete phonon contribution and, when present, the radiative contribution. Defining the exact coherent propagator by
$\bigl(\mathcal U_sX\bigr)_{ij}=e^{-i\omega_{ij}s}X_{ij}$, one Lawson step is
\begin{equation}
\label{eq:sup_lawson_stages}
\begin{aligned}
K_1&=\mathcal R(t,\rho),\\
K_2&=\mathcal U_{-h/2}\mathcal R\!\left(
t+\frac h2,\mathcal U_{h/2}\!\left[\rho+\frac h2K_1\right]\right),\\
K_3&=\mathcal U_{-h/2}\mathcal R\!\left(
t+\frac h2,\mathcal U_{h/2}\!\left[\rho+\frac h2K_2\right]\right),\\
K_4&=\mathcal U_{-h}\mathcal R\!\left(
t+h,\mathcal U_h\!\left[\rho+hK_3\right]\right),
\end{aligned}
\end{equation}
\begin{equation}
\label{eq:sup_lawson_update}
\rho(t+h)=\mathcal U_h\!\left[
\rho+\frac h6\left(K_1+2K_2+2K_3+K_4\right)\right].
\end{equation}
The complete Schr\"odinger-picture right-hand side is passed to the integrator. After each Lawson step, the matrix is Hermitized and trace-normalized. SBR evolves the closed population equation with classical fourth-order Runge--Kutta, using the phonon rates of Eq.~\eqref{eq:sbr_directional_rate} and for incoherent radiation the optical rates specified in Sec.~\ref{sec:redfield}. The population sum is normalized after each step, and the damped FC coherences are reconstructed from Eq.~\eqref{eq:sbr_coherence_coefficient}. 

MASH uses the same one-femtosecond physical step with a symmetric electronic--momentum--coordinate--momentum--electronic splitting and Cayley propagation of the harmonic bath. The solver locates $S_z=0$ crossings by safeguarded secant and bisection refinement of the trial step on the incoming surface. It checks the outgoing crossing direction before rescaling the momentum, subdivides unresolved events, and propagates the remaining interval after each resolved hop. An allowed crossing rescales the mass-weighted momentum component parallel to the nonadiabatic direction of Eq.~\eqref{eq:mannouch_rescaling_direction}, and a frustrated crossing reverses that component and retains the active surface. The nominal integration step remains $1\,\fs$, with local refinement for crossing resolution. The operator comparisons use stored frames at $2\,\fs$ intervals. The noise-averaged radiative source is inserted at the midpoint of the sampled time interval, with half-step propagation before and after insertion. Energies are stored in eV. The numerical time variable is $\tau=t/(\hbar/\eV)$, with $\hbar/\eV=0.6582119569\,\fs$, so the physical term $-i\omega_{ij}\rho_{ij}$ becomes $-i\Delta_{ij}\rho_{ij}$ when $\Delta_{ij}$ is inserted as its numerical value in eV.  The same conversion maps the total absorption rate
$R_0=9.48427\times10^{-10}\,\fs^{-1}$ to $R_0(\hbar/\eV)=6.24266\times10^{-10}$ in propagation units.

\section{Long-time wavepacket dynamics}
\label{app:long_time}

The main-text figures focus on the first 250~fs, where the spatial consequences of preparation and secularization are most apparent. We further propagated dynamics extending to 3~ps, allowing us to test whether the early ordering develops into a growing separation or is attenuated by subsequent phonon relaxation.
\begin{figure}[!b]
\includegraphics[width=\textwidth]{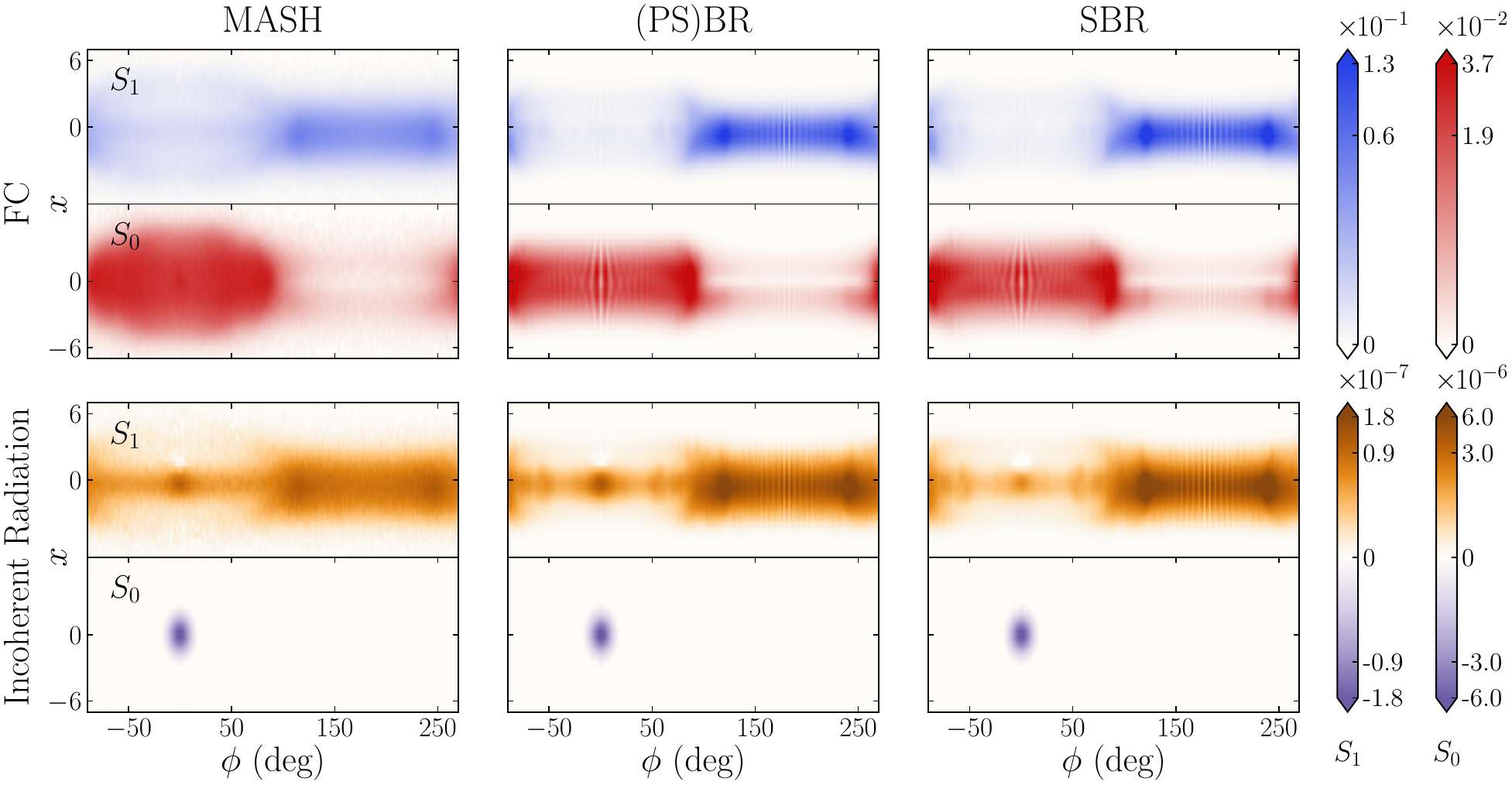}
\caption{Late-time coordinate structure at 3~ps. Columns show MASH, BR (FC) or PSBR (incoherent radiation), and SBR, with $S_1$ stacked above $S_0$ in every block. For FC, we have ordinary phonon-only densities $\rho_n(t)$. For radiation, the response $\delta\rho_n^{\rm rad}(t)$ is plotted, with the positive $S_1$ gain in orange and the negative $S_0$ depletion in purple. Within each strand and electronic sheet, one fixed color limit is shared by the three methods, with the four numerical limits printed on the color bars. The incoherent-radiation row uses the same physical sign selection and fixed Gaussian display filter as Fig.~\ref{fig:gs_radiative_isolate}. All maps use the common $28\times210$ coordinate grid. MASH contains $10^7$ trajectories, and BR calculations use the positive-parity block through $3.00141\,\eV$.}
\label{fig:long_time}
\end{figure}
Fig.~\ref{fig:long_time} compares these final coordinate records using the same physical quantities as in the main text. The upper row shows the ordinary FC density, while the lower row gives the direct weak-light radiative response. For FC dynamics, the late BR and SBR densities become visually very similar on both electronic sheets. Their early difference therefore does not grow into a permanently distinct coordinate pathway. It is progressively washed out as the packet spreads and relaxes. MASH retains a smoother phase-space texture, as expected from its trajectory histogram and classical nuclear representation, but places density over the same broad torsional regions and reproduces the same qualitative sheet redistribution, thus showing long-time agreement in spatial support and overall structure. The incoherent response follows similar trends, at 3~ps PSBR and SBR approach nearly the same extended $S_1$ gain and localized $S_0$ depletion, while MASH recovers the same broad spatial organization with less fine vibronic structure. This contextualizes the effect of collective and secular preparation occurring within a transient window, before phonon relaxation carries all three responses into the same broad regions of coordinate space.

\section{Partial Wigner Transforms}
\label{sec:si_wigner}

For BR, the diabatic components of each retained eigenstate are evaluated by Fourier interpolation in $\phi$. At fixed torsion $\phi$, we trace over the two diabatic electronic states and integrate over torsional momentum, giving tuning-coordinate kernel $K_\phi(x_1,x_2;t)=\sum_{a=0,1}\langle S_a,x_1,\phi|\rhat(t)|S_a,x_2,\phi\rangle$. The trace sums the two diagonal electronic blocks and retains the off-diagonal nuclear matrix elements ($x_1\ne x_2$) within each. Electronic coherences can influence the evolution of these blocks but do not enter the trace directly. By linearity, the Wigner transform of $K_\phi$ is the sum of the $S_0$ and $S_1$ nuclear Wigner contributions,
\begin{equation}
\mathcal W_x(\phi,x,p_x;t)=\frac{1}{2\pi\hbar}
\int\dd y\,e^{-ip_xy/\hbar}K_\phi(x+y/2,x-y/2;t).
\label{eq:si_wigner_tuning}
\end{equation}
Integration over $x$ and $p_x$ gives the torsional density at $\phi$, so each slice retains its weight per radian of torsion. For the BR calculations, $[V_a]_{in}=\sqrt{\Delta x}\,\psi_n^{(a)}(x_i,\phi)$ and $c$ is the initial state vector in the retained vibronic basis, so $\rho(0)=cc^\dagger$. To reduce floating-point cancellation at the conical intersection, we evaluate $K^{\rm DVR}(t)=\sum_a[(V_ac)(V_ac)^\dagger+V_a(\rho(t)-\rho(0))V_a^\dagger]$, which is identical to $\sum_a V_a\rho(t)V_a^\dagger$. In the sinc-DVR basis, $K^{\rm DVR}_{ij}(t)=\Delta x\,K_\phi(x_i,x_j;t)$ and $b=2(\pi/\Delta x-|p_x|/\hbar)$ for $|p_x|\leq\pi\hbar/\Delta x$. Integrating over $y$ in Eq.~\eqref{eq:si_wigner_tuning} gives
\begin{equation}
\mathcal W_x(\phi,x,p_x;t)
=\frac{\Delta x\,b}{2\pi^2\hbar}\sum_{i,j}
\operatorname{Re}\!\left[K^{\rm DVR}_{ij}(t)e^{-ip_x(x_i-x_j)/\hbar}\right]
\operatorname{sinc}\!\left[b\left(x-\frac{x_i+x_j}{2}\right)\right],
\label{eq:si_wigner_sinc}
\end{equation}
where $\operatorname{sinc}(z)=\sin(z)/z$ and $\operatorname{sinc}(0)=1$. We evaluate the transform on a uniform $281\times321$ grid spanning $|x|\leq7$ and $|p_x|\leq\pi\hbar/\Delta x$.

For the torsional Wigner distributions, we fix $x=0$ and integrate over the tuning momentum. For BR and SBR following FC excitation and for PSBR and SBR under incoherent excitation, we use the full vibronic state. The resulting torsional kernel is $K_x(\phi_1,\phi_2;t)=\sum_{a=0,1} \langle S_a,x,\phi_1|\rhat(t)|S_a,x,\phi_2\rangle$. We evaluate
\begin{equation}
\mathcal W_\phi(\phi,x,n\hbar;t)
=\frac{1}{\pi\hbar}\int_{-\pi/2}^{\pi/2}
\dd X\,e^{-2inX}K_x(\phi+X,\phi-X;t),
\label{eq:si_wigner_torsion}
\end{equation}
where the angular arguments are understood modulo $2\pi$ and
$p_\phi=n\hbar$, with $n\in\mathbb Z$~\cite{berry77wigner}. We evaluate the integral analytically in the angular Fourier basis using
\begin{equation}
\frac{1}{\pi}\int_{-\pi/2}^{\pi/2}\dd X\,e^{idX}
=\operatorname{sinc}\!\left(\frac{\pi d}{2}\right),
\qquad d=m+\ell-2n,
\end{equation}
where $m$ and $\ell$ index the angular Fourier modes. We use $\hbar=1$ and evaluate the distribution at integer momenta from $-105$ to $105$ and angular intervals of $0.5^\circ$.
For MASH we bin the electronic trace $\Tr R_{\rm M}=w_{\rm P}$ directly in nuclear phase space. At fixed $\phi$ we use an angular window of width $2\pi/210$ centered on the stated angle and $56\times56$ bins in $(x,p_x)$ over the same ranges as the BR panels. At $x=0$ we use a window of width $\Delta x=14/27$ centered on zero, $210$ equal angular bins over $[-90^\circ,270^\circ)$ and unit-width momentum bins centered on the integers from $-105$ to $105$. The unplotted momentum is unrestricted. We divide each weighted sum by the bin area and slice width, measuring angles in radians. For incoherent excitation we add the phonon-only contribution and the paired gain-minus-loss response of Eq.~\eqref{eq:paired_source} before dividing by their combined trace over the entire ensemble.
Within each figure all panels share a symmetric color scale.
We map the absolute weight relative to the color limit to intensity with exponent $0.35$ for the tuning mode and $\log(0.14)/\log(0.01)$ for torsion. Figures~\ref{fig:wigner_fc_cis} and~\ref{fig:wigner_rad_cis} show the tuning mode at the cis minimum. Figures~\ref{fig:wigner_fc_ci} and~\ref{fig:wigner_rad_ci} show the corresponding distributions at the second conical intersection. At $t=0$ the incoherent-excitation panels show the initial state before any optical contribution.

\begin{figure}[!p]
\setlength{\abovecaptionskip}{2pt}
\includegraphics[width=\textwidth]{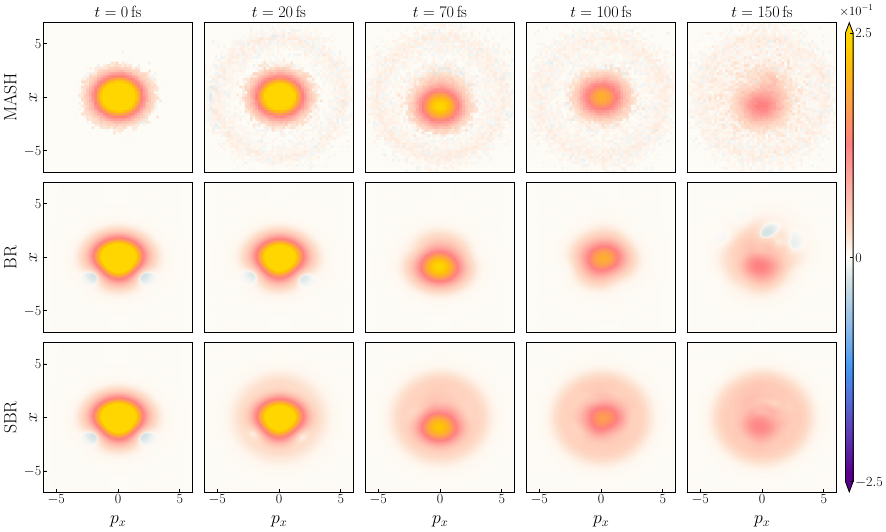}
\caption{Tuning-mode nuclear Wigner distribution $\mathcal W_x(0,x,p_x;t)$ at the cis minimum following Franck--Condon excitation. Rows show MASH, full nonsecular phonon BR and SBR. Columns show the four times in Fig.~\ref{fig:wigner_fc_ci} and the endpoint at $150\,\fs$. All panels share a symmetric, nonlinear color scale.}
\label{fig:wigner_fc_cis}

\vspace{12pt}

\includegraphics[width=\textwidth]{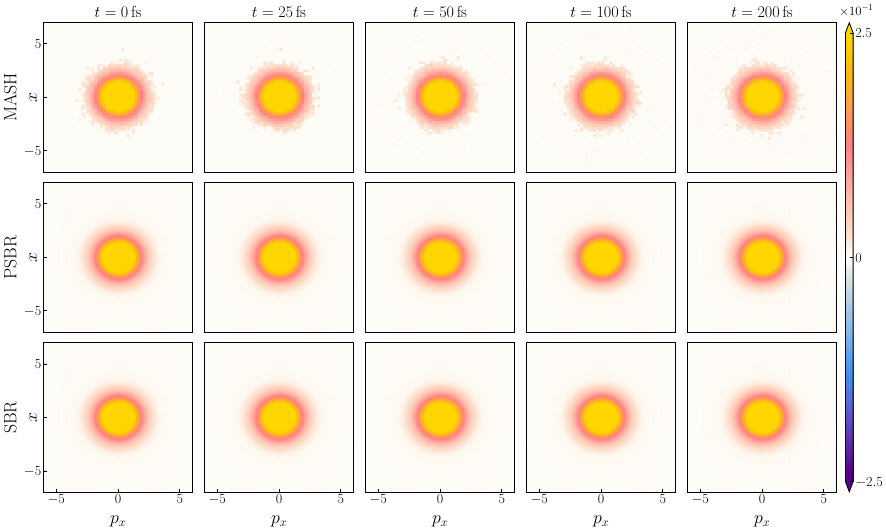}
\caption{Tuning-mode nuclear Wigner distribution $\mathcal W_x(0,x,p_x;t)$ of the full illuminated state at the cis minimum, including the optical ground contribution. Rows show MASH, PSBR and SBR. Columns show $t=0$, $25$, $50$, $100$ and $200\,\fs$.}
\label{fig:wigner_rad_cis}
\end{figure}

\begin{figure}[ht!]
\setlength{\abovecaptionskip}{2pt}
\includegraphics[width=\textwidth]{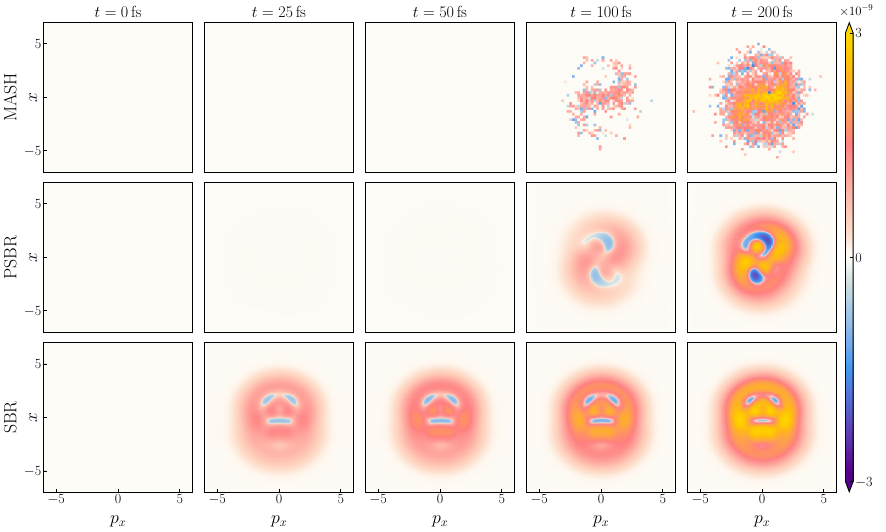}
\caption{Tuning-mode nuclear Wigner distribution $\mathcal W_x(\phi,x,p_x;t)$ of the full illuminated state under incoherent radiation at $\phi=266.70^\circ$, the second 2S2M conical-intersection angle. Rows show MASH, PSBR and SBR. Columns show $t=0$, $25$, $50$, $100$ and $200\,\fs$, as in Fig.~\ref{fig:wigner_rad_cis}. As in Fig.~\ref{fig:wigner_fc_ci}, we sum the two diabatic electronic contributions and integrate over the torsional momentum. Isolated negative bins in the MASH row are sampling noise from the gain-minus-loss estimator.}
\label{fig:wigner_rad_ci}
\end{figure}

\section{Coordinate grids, display, and reconstruction}
\label{sec:si_reconstruction}

The coordinate-density panels in Figs.~\ref{fig:vibronic_structure}, \ref{fig:fc_dynamics}, \ref{fig:gs_radiative_isolate} and~\ref{fig:long_time} use the $N_x\times N_\phi=28\times210$ grid
\begin{equation}
x_i=-7+\frac{14\,i}{27},\qquad
\phi_k=-\frac{\pi}{2}+\frac{2\pi k}{210},\qquad
i=0,\ldots,27,\quad k=0,\ldots,209.
\label{eq:sup_plot_grid}
\end{equation}
MASH coordinate densities are histogrammed on cells centered at these nodes, and BR densities are evaluated at the same nodes from the DVR eigenvectors. For Fig.~\ref{fig:vibronic_structure}, $W_{a,n}(x_i,\phi_k)=|[C_a]_{(i,k),n}|^2$ is the squared DVR coefficient of eigenstate $n$ on diabatic sheet $a$. Each energy level is drawn as segments between adjacent torsional nodes, colored by the $x$-marginalized $S_1$ fraction
\begin{equation}
f_n(\phi_k)=\frac{M_{1,n}(\phi_k)}{M_{0,n}(\phi_k)+M_{1,n}(\phi_k)},
\qquad
M_{a,n}(\phi_k)=\sum_i W_{a,n}(x_i,\phi_k),
\label{eq:figure1_local_composition}
\end{equation}
averaged over the two nodes bounding each segment. The three representative states use this value directly, with the remaining levels binned into 90 color levels. Within each figure and preparation, the coordinate maps in Figs.~\ref{fig:fc_dynamics}, \ref{fig:gs_radiative_isolate} and~\ref{fig:long_time} use one fixed color limit per electronic sheet, shared by all methods and times shown. Before smoothing, each map retains the positive part of the FC density on each sheet, or the positive $S_1$ and negative $S_0$ parts of the radiative response. The selected map is smoothed with a Gaussian filter of standard deviations $(0.225,0.325)$ grid cells in $(x,\phi)$ with nearest-edge extension, mapped to color intensity with exponent $\log(0.14)/\log(0.01)$, and rendered with bilinear interpolation between nodes. The representative-state maps in Fig.~\ref{fig:vibronic_structure} show $W_{a,n}$ with the same intensity exponent and linear interpolation without filtering, with the color limit on each sheet set to the 99.7th percentile pooled over the three states. For the yield of Eq.~\eqref{eq:quantum_yield}, BR integrates the unfiltered density, giving half weight to nodes on a cis--trans window boundary. MASH uses weighted trajectory counts in the same windows. Under incoherent excitation, the BR yield uses the normalized excited block and the MASH yield uses the gain branch. 

For Fig.~\ref{fig:operator_discrepancy}, the MASH operator is reconstructed with a finite-bin approximation to the nuclear inverse Wigner transform. In native $\hbar=1$ units, the continuum inverse Wigner kernel is obtained by integrating the matrix-valued phase-space distribution against $\exp[iP\cdot(R-R')]$ at the midpoint $(R+R')/2$. Under incoherent excitation, only the source-weighted gain after insertion enters this operator. At each saved time, each record is assigned to the nearest coordinate-midpoint bin on a $(2N_x-1)\times 2N_\phi$ grid starting at the first DVR nodes, with spacings $\Delta x/2$ and $\Delta\phi/2$. The angular index is reduced modulo $2N_\phi$, and records whose $x$-midpoint index lies outside $0,\ldots,2N_x-2$ are discarded. 

The momenta $p_x$ and $p_\phi$ are reduced modulo $2\pi/\Delta x$ and $2\pi/\Delta\phi$, respectively, and assigned by floor division to $N_{p_x}=2N_x-1$ and $N_{p_\phi}=N_\phi$ equal bins. Summing the fixed-diabatic kernel entries $[R_{\rm M}]_{ab}$ over records in midpoint bin $q=(q_x,q_\phi)$ and momentum bin $(u,v)$ gives $H_q^{ab}(u,v)$. The bin-centered inverse transform is
\begin{equation}
F_q^{ab}(d_x,d_\phi)
=\frac{1}{N_{\rm valid}}
\sum_{u=0}^{N_{p_x}-1}\sum_{v=0}^{N_{p_\phi}-1}
H_q^{ab}(u,v)
\exp\!\left[2\pi i\left(
\frac{(u+\tfrac12)d_x}{N_{p_x}}
+\frac{(v+\tfrac12)d_\phi}{N_{p_\phi}}
\right)\right],
\label{eq:binned_characteristic}
\end{equation}
where $N_{\rm valid}$ is the number of in-domain records at that time. For row node $(i,k)$ and column node $(j,l)$,
\[
\begin{aligned}
d_x&=i-j, & d_\phi&=\bigl((k-l+N_\phi/2)\bmod N_\phi\bigr)-N_\phi/2,\\
q_x&=i+j, & q_\phi&=(2l+d_\phi)\bmod 2N_\phi.
\end{aligned}
\]
The nuclear kernel is $K^{ab}_{(i,k),(j,l)}=F_q^{ab}(d_x,d_\phi)$. With $C_a$ restricted to the retained eigenstates, its projection into the vibronic basis is
\begin{equation}
Q=C^{\top}\mathcal K C,\qquad
C=\begin{pmatrix}C_0\\C_1\end{pmatrix},\qquad
\mathcal K=\begin{pmatrix}K^{00}&K^{01}\\K^{01\dagger}&K^{11}\end{pmatrix}.
\label{eq:projected_operator}
\end{equation}
We evaluate the projection on the parity-folded grid, using double precision throughout. We Hermitize $Q$ and rescale it by $N_{\rm valid}/N_{\rm traj}$ to obtain $X(t)$ per launch. For the radiative response, only trajectories whose source insertion precedes $t$ contribute, while the denominator remains the total number of launches $N_{\rm traj}=10^7$. We use the optical gain branch for Fig.~\ref{fig:operator_discrepancy}(b). MASH coordinate densities, yields and Wigner distributions are obtained directly from the trajectories.

The applicability of the superfidelity distance $C'$ to the reconstructed MASH operator follows by considering the Hilbert--Schmidt ball $B_N=\{X=X^\dagger:\Tr X=1,\ \Tr(X^2)\leq 1\}$.
For $X\in B_N$, introduce the unit-vector embedding $\Phi(X)=(X,\sqrt{1-\Tr(X^2)})$, following Miszczak \emph{et al.}%
~\cite{miszczak09superfidelity}.
With the direct-sum inner product
$\langle(X,x),(Y,y)\rangle=\Tr(XY)+xy$, we have $\langle\Phi(A),\Phi(B)\rangle=G(A,B)$ and hence
\begin{equation}
C'(A,B)=\sqrt{1-G(A,B)}
       =\frac{1}{\sqrt{2}}\lVert\Phi(A)-\Phi(B)\rVert_2 .
\label{eq:superfidelity_chordal_metric}
\end{equation}
Thus $C'$ inherits non-negativity, symmetry and the triangle inequality from the Euclidean distance. Since the first component of $\Phi(X)$ is $X$ itself, the embedding is injective and $C'(A,B)=0$ if and only if $A=B$. Therefore $C'$ is a metric on all of $B_N$. A reconstructed MASH operator can lie outside $B_N$, in which case we contract those instances radially towards the maximally mixed operator. For a Hermitian, trace-one $X$, define
\begin{equation}
\overline X
=\frac{\hat I_N}{N}
+\alpha\left(X-\frac{\hat I_N}{N}\right),
\qquad
\alpha=
\begin{cases}
1, & \Tr(X^2)\leq 1,\\[2pt]
\displaystyle\sqrt{\frac{1-1/N}{\Tr(X^2)-1/N}},
& \Tr(X^2)>1.
\end{cases}
\label{eq:radial_bn_contraction}
\end{equation}
This leaves every operator already in $B_N$ unchanged and maps an outward excursion to the boundary $\Tr(\overline X^2)=1$. In the $10^7$-trajectory calculations in this work, the MASH radiation reconstructions at $2$, $4$, $6$, and $8\,\fs$ have radial factors $0.852952$, $0.954402$, $0.987383$, and $0.979703$, respectively. All other operators compared in Fig.~\ref{fig:operator_discrepancy} already lie in $B_N$, with no FC MASH operator requiring contraction. For the radiative distance in Fig.~\ref{fig:operator_discrepancy}(b), the optical-ground row and column are first removed from all three operators. In both panels, each operator is Hermitized, trace-normalized and, if its purity exceeds one, radially contracted according to Eq.~\eqref{eq:radial_bn_contraction}.


\makeatletter
\immediate\write\@auxout{\string\def\string\@extra@binfo{}}
\makeatother
\endgroup
\end{document}